\documentclass[%
 reprint,
 amsmath,amssymb,
 aps,
 prd,
 floatfix,
]{revtex4-2}

\usepackage{graphicx}
\usepackage{dcolumn}
\usepackage{bm}
\usepackage{xcolor}
\usepackage{hyperref}

\begin{document}

\title{Probing Hadronic Interaction Models with Hybrid Muon Observables in Air Showers: Prospects for IceCube}

\author{Lilly Pyras}
\email{lilly.pyras@utah.edu}
\author{Dennis Soldin}%
 \email{dennis.soldin@utah.edu}
\affiliation{%
 Department of Physics and Astronomy, University of Utah, Salt Lake City, UT 84112, USA
}%

\author{Felix Riehn}
 \email{felix.riehn@tu-dortmund.de}
\affiliation{
 Department of Physics, TU Dortmund University, 44221 Dortmund, Germany \vspace{1em}
}


\begin{abstract}
The number of muons in cosmic-ray air showers is not described consistently by hadronic interaction models, a discrepancy known as the \emph{Muon Puzzle}, and it remains unclear at which stage of the shower development it arises. Hybrid detectors such as the IceCube Neutrino Observatory, which combines a surface array with a deep in-ice detector, can measure low-energy muons above about 1\,GeV and high-energy muons above about 500\,GeV in the same air shower. Using simulations with seven hadronic interaction models, we study the numbers of low- and high-energy muons, and the apparent maximum muon production depth, and quantify how well such a hybrid measurement can distinguish the models. The muon numbers mainly reflect the fraction of energy that remains in the hadronic cascade, and the production depth where the cascade develops, so that their combination can distinguish the largest model differences from a change in the primary mass composition. With uncertainties as in published measurements, only models that differ most, such as Sibyll~2.1 and Sibyll$^\bigstar$, can be separated at $3\sigma$. If a hybrid measurement agrees with Sibyll~2.1, all post-LHC models would deviate from it by more than $1\sigma$, and improving the low-energy muon number to about 6\% would reject them at $3\sigma$. A hybrid measurement can thus test at which stage of the cascade the discrepancy arises.
\end{abstract}

\maketitle


\section{Introduction}
\label{sec:intro}
Cosmic rays are atomic nuclei that reach the Earth with energies up to $10^{11}$\,GeV. Despite precise measurements of their energy spectrum over many orders of magnitude, their sources remain unknown, the underlying acceleration mechanisms are not fully understood, and several features of the observed spectrum lack a consistent interpretation~\cite{Coleman:2022abf}. A key to these questions is the mass composition, which is still only weakly constrained at high energies. Above about $10^{5}$\,GeV, the flux is too low for direct measurements, and cosmic rays are observed indirectly through the cascades of secondary particles they initiate in the atmosphere, known as extensive air showers (EAS). Their energy, mass and arrival direction therefore have to be inferred from air-shower measurements with ground-based detectors. In particular, the determination of energy and mass relies on accurate modeling of the air-shower development. This modeling is based on hadronic interaction models that have to be extrapolated far beyond accelerator energies, since the highest-energy cosmic rays correspond to center-of-mass energies more than an order of magnitude above those reached at the Large Hadron Collider~\cite{Albrecht:2021cxw,Albrecht:2025kbb}. In addition, air-shower development is dominated by soft quantum chromodynamic processes, which cannot be calculated from first principles, so that the models rely on phenomenological descriptions tuned to accelerator data. Interactions at the highest energies, in the forward region, and of pions and kaons with air nuclei remain poorly constrained.

Among the shower components, muons are particularly sensitive to the hadronic interactions, since they originate mainly from the decays of charged pions and kaons and thus trace the hadronic cascade, whereas the electromagnetic component is fed by the decays of neutral pions. Together with the depth of the shower maximum, $X_\mathrm{max}$, measured with fluorescence~\cite{PierreAuger:2026qbt}, air-Cherenkov~\cite{Prosin:2015voa} or radio detectors~\cite{Buitink:2016nkf, PierreAuger:2023rgk, PierreAuger:2023lkx}, the number of muons is one of the main observables to infer the primary mass~\cite{Kampert_2012, Supanitsky:2022zcw}, in particular for surface detector arrays~\cite{KASCADE:2005ynk, IceCube:2019hmk}. 

A major challenge for the modeling is a persistent discrepancy between the observed and simulated number of muons in EAS, commonly referred to as the \emph{Muon Puzzle} (for a review, see Ref.~\cite{Albrecht:2021cxw}). Measurements, in particular from the Pierre Auger Observatory, indicate a significant excess of muons relative to predictions from current hadronic interaction models~\cite{PierreAuger:2014ucz, PierreAuger:2016nfk,PierreAuger:2024neu}. A systematic meta-analysis of data from nine different air-shower experiments has revealed an energy-dependent trend in these discrepancies, with high statistical significance~\cite{Dembinski:2019uta,Soldin:2021wyv,Cazon:2020zhx}. These results point to deficiencies in the modeling of hadronic interactions~\cite{Albrecht:2021cxw,Albrecht:2025kbb,ArteagaVelazquez:2023fda}. The Pierre Auger Observatory has also measured the shower-to-shower fluctuations of the muon number for energies above $4\times10^{9}$\,GeV, i.e.\ above the energy range considered in this work, and found them in agreement with the model predictions~\cite{PierreAuger:2021qsd}. Since the fluctuations are mainly determined by the first interaction~\cite{Cazon:2018gww}, whereas the average muon number is underestimated, the muon deficit is commonly attributed to small deviations in the hadronic particle production that add up over many generations of the cascade, and not to a single large deviation in the first interaction~\cite{Albrecht:2021cxw}. This interpretation, however, relies on low-energy muons ($\sim$GeV), which are produced in the late stages of the shower and dominate current EAS measurements, whereas high-energy muons, which originate from the first interactions, are less well measured. It therefore remains unclear at which stage of the shower development the observed discrepancies arise.

The IceCube Neutrino Observatory (IceCube) offers a unique possibility to address this question, since it combines a surface array with a deep in-ice detector~\cite{Aartsen:2016nxy}. Its surface array, IceTop~\cite{IceCube:2012nn}, has measured the density of GeV muons at 600 and 800\,m from the shower axis for primary energies between $2.5\times10^{6}$ and $1.2\times10^{8}$\,GeV~\cite{IceCubeCollaboration:2022tla}. For realistic composition models, the measured densities are close to the expectations of Sibyll~2.1~\cite{Ahn:2009wx}, whereas the post-LHC models EPOS-LHC~\cite{Pierog:2013ria} and QGSJet-II-04~\cite{Ostapchenko:2013pia} predict higher densities than observed for any of the composition models considered, up to about $10^8$\,GeV. The mean number of muons with $E_\mu > 500$\,GeV, measured with the in-ice detector in coincidence with IceTop between $2.5\times10^{6}$ and $10^{8}$\,GeV, agrees with the simulations, but together with the GeV muon measurement indicates an inconsistency for EPOS-LHC~\cite{IceCube:2025baz}. In these analyses, the high-energy muons are measured per shower, whereas the low-energy muon density is obtained statistically from many showers. Improved reconstruction methods aim to measure both per shower in future analyses~\cite{IceCube:2023suf,Mark:ICRC2025,Lincoln:ICRC2025, LillyICRC25, Draper_2026}.

High-energy muons originate predominantly from the first interactions~\cite{Albrecht:2021cxw, IceCube:2025baz} and low-energy muons mostly from the later stages of the cascade~\cite{Matthews:2005sd, Reininghaus:2021zge}. Measuring both in the same air shower therefore probes how the energy is shared between the early and late stages of the shower development, and shows whether the muon discrepancy extends to the TeV scale~\cite{Albrecht:2021cxw, IceCube:2025baz}. Their ratio reflects the shape of the muon energy spectrum, which recent measurements suggest is not well described by the models~\cite{PierreAuger:2025eiw, KASCADE-Grande:2017wfe}, and the uncertainty of the primary energy scale largely cancels in it (Sec.~\ref{sec:sep_sys}). The apparent maximum muon production depth adds information on where the muons are produced. Together with the muon numbers, it shows whether a model changes the depth at which the cascade develops, e.g.\ through the cross sections and elasticity of the first interactions, or only the number of muons produced in each generation.

In this work, we use Monte Carlo simulations of extensive air showers to investigate how well hybrid measurements of complementary muon observables can test hadronic interaction models. We compare seven hadronic interaction models under IceCube-like conditions, including the recent models EPOS-LHC-R~\cite{Pierog:2025ixr}, QGSJet-III~\cite{Ostapchenko:2024jsg} and Sibyll$^\bigstar$~\cite{Riehn:2024prp}. These three models represent different approaches to the modeling that are compatible with accelerator data. Sibyll$^\bigstar$ was designed to describe the muon number measured by the Pierre Auger Observatory, and EPOS-LHC-R describes air-shower data better than its predecessor with the same accelerator constraints. We use their differences as benchmarks, i.e.\ we study whether a hybrid measurement is sensitive to model differences of this size, rather than identifying the origin of the discrepancy between simulations and data. To this end, we first investigate the muon energy spectrum and the numbers of low- and high-energy muons in Sec.~\ref{sec:Nmu} for different primary masses and hadronic interaction models. We show that the two muon numbers are sensitive to different aspects of the model predictions, the overall number of muons and the shape of the muon energy spectrum. We then investigate the longitudinal and lateral distributions of muons in Secs.~\ref{sec:long} and~\ref{sec:lat}, respectively, and assess the additional information provided by these observables. Finally, in Sec.~\ref{sec:modelsep}, we combine the muon numbers with the apparent maximum muon production depth and quantify how well the models can be distinguished for assumed experimental uncertainties and which uncertainties would be required to separate them. We also estimate how significantly the post-LHC models would be rejected if a hybrid measurement agrees with the predictions of Sibyll~2.1, as suggested by the low-energy muon density previously measured with IceTop. Throughout the analysis, we investigate the impact of the assumed cosmic-ray mass composition on the resulting sensitivity. All observables are evaluated at ground level from the simulated showers, without simulating the detector response, and experimental effects enter only through the assumed uncertainties. This is a phenomenological study based only on public information and does not represent an official IceCube result. Preliminary results of this study were presented in Refs.~\cite{Pyras:2025rjf, Pyras:ISVHECRI2026}.

\section{Number of Muons in EAS}
\label{sec:Nmu}
The muon content of an extensive air shower depends on the properties of the primary cosmic ray, in particular its mass, energy, and arrival direction. To quantify these dependencies, we simulate air showers with \mbox{CORSIKA~7}~\cite{Heck:1998vt}. High-energy hadronic interactions are simulated with seven different hadronic interaction models, which are introduced below, and low-energy interactions with FLUKA~\cite{Ferrari:2005zk, Ballarini:2024fluka}. No thinning is applied. For each model, we simulate 100 showers each for proton, helium, oxygen, and iron primaries with energies $E_0 = 10^6$, $10^7$, $10^8$, and $10^9$\,GeV and zenith angles $\theta = 0^\circ$, $31.8^\circ$, and $45.6^\circ$ ($\cos\theta = 1.00$, 0.85, and 0.70). The observation level is at 2840\,m above sea level, as for IceTop~\cite{IceCube:2012nn}. This corresponds to an atmospheric depth of 698\,g/cm$^2$ for vertical showers and to slant depths of 821 and 998\,g/cm$^2$ for $\cos\theta = 0.85$ and 0.70. The atmospheric profile corresponds to South Pole conditions in April~\cite{DeRidder:2019ofg}. Further simulation settings are given in Appendix~\ref{app:sim}.
\begin{figure*}[!t]
\includegraphics[width=0.45\textwidth]{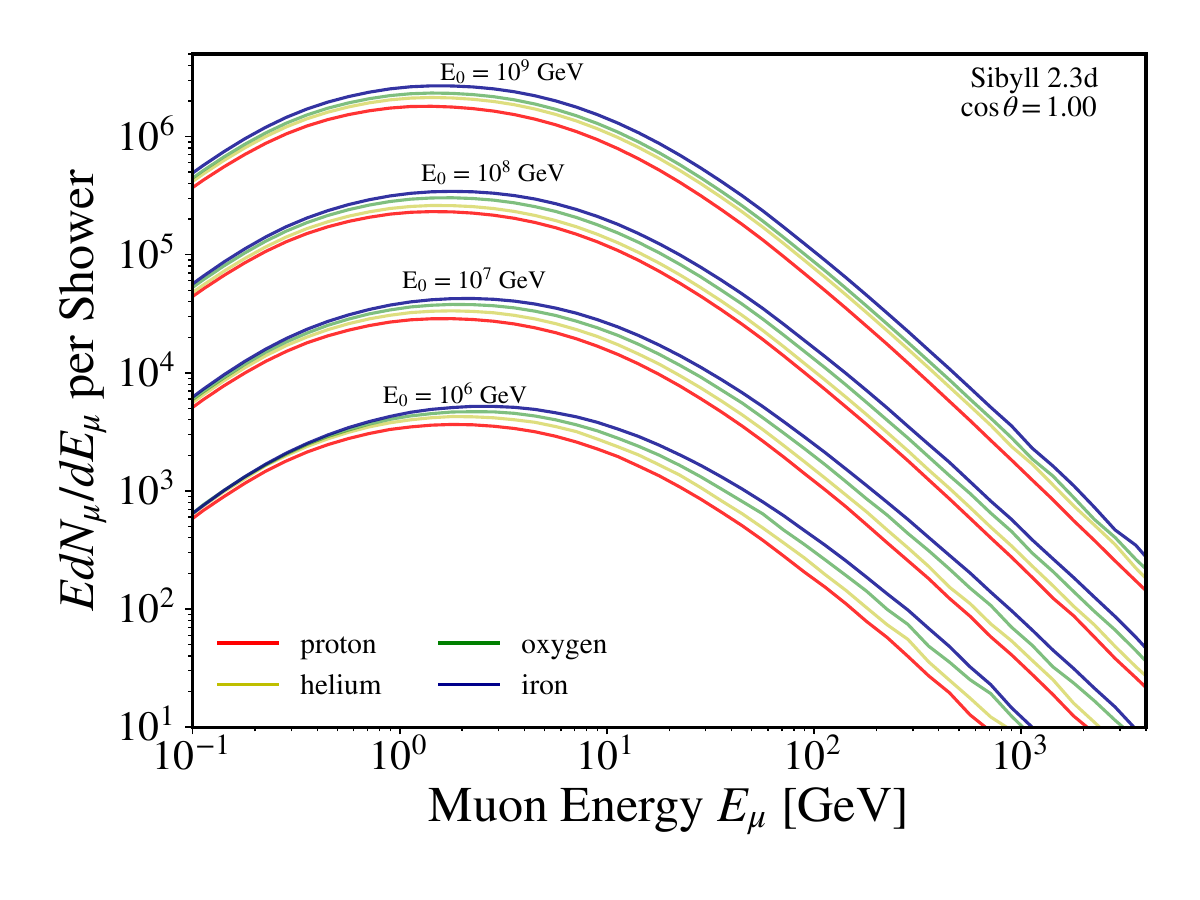}
\includegraphics[width=0.45\textwidth]{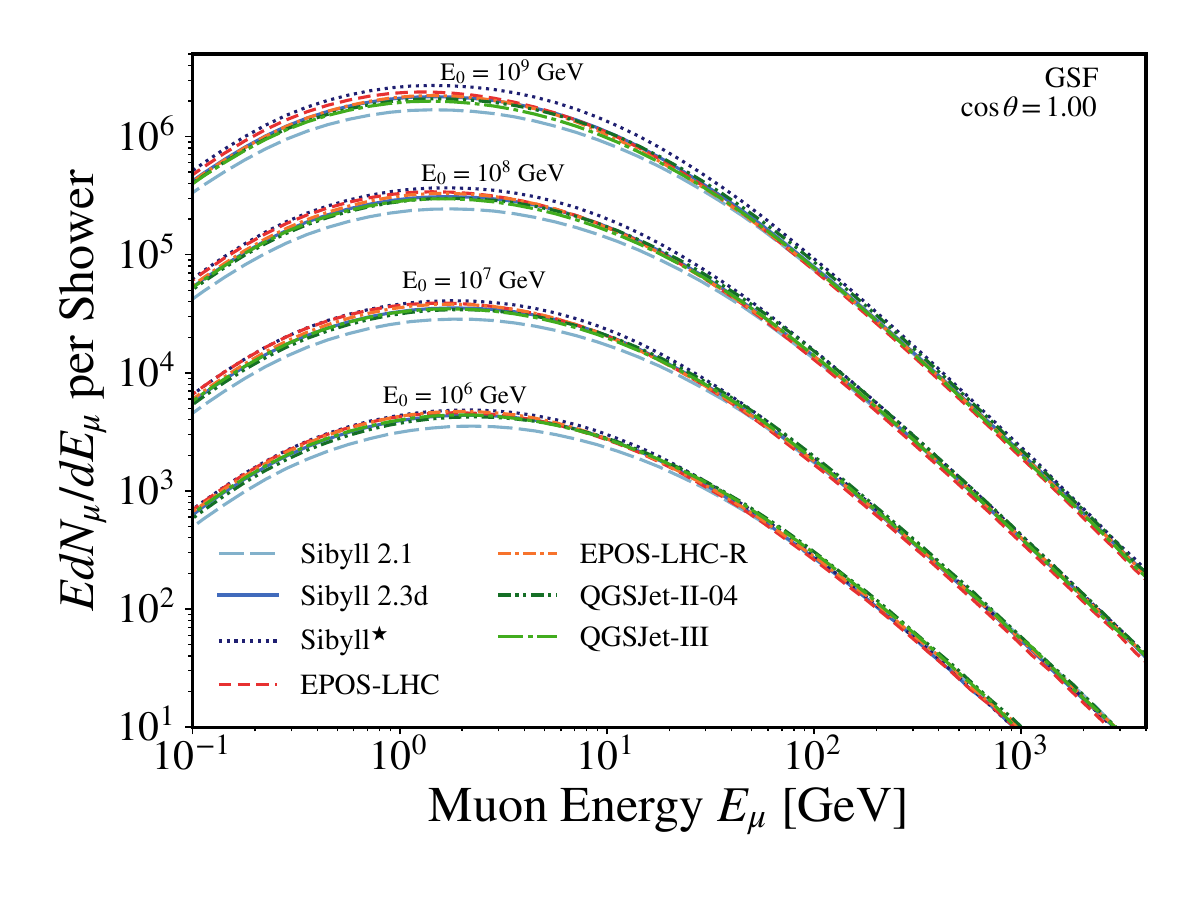}
\includegraphics[width=0.45\textwidth]{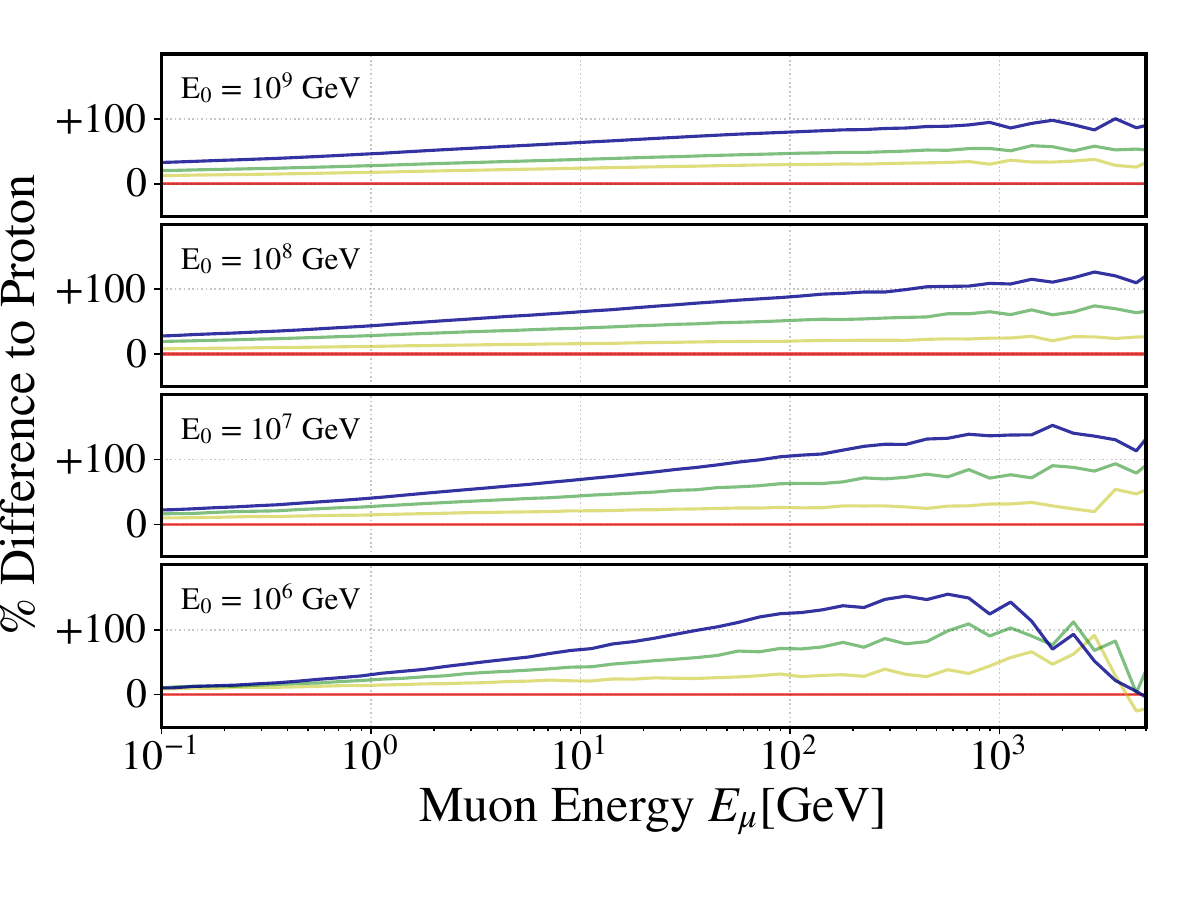}
\includegraphics[width=0.45\textwidth]{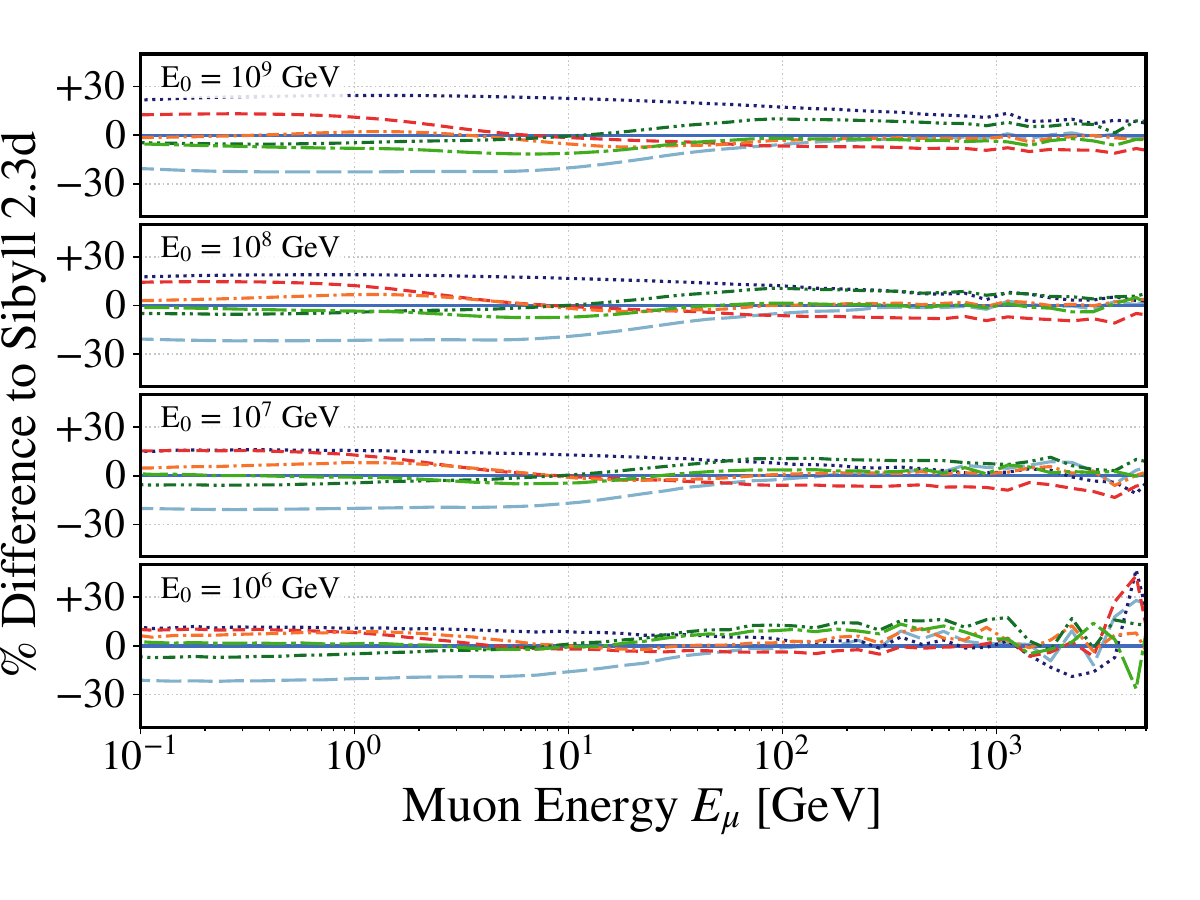}
\caption{Average muon energy spectra obtained from CORSIKA simulations for proton, helium, oxygen, and iron primaries at energies $E_0 = 10^6$, $10^7$, $10^8$, and $10^9$\,GeV with $\cos\theta = 1.00$. Left column: Spectra for different primary particles using Sibyll~2.3d, together with the ratios relative to proton showers. Right column: Spectra for different hadronic interaction models, weighted with the mass fractions of the GSF 2026 composition model~\cite{fedynitch2026globalsplinefitunified} (GSF-weighted), together with the ratios relative to Sibyll~2.3d for each primary energy. At $E_0 = 10^6$\,GeV, the spectra and ratios fluctuate above $E_\mu \approx 1$\,TeV because of the small number of muons.}
\label{fig:muon_spectrum}
\end{figure*}

\subsection{Primary Particle}
Figure~\ref{fig:muon_spectrum} (left) shows the average differential muon energy spectra at ground level, $E_\mu\,\mathrm{d}N_\mu/\mathrm{d}E_\mu$ per vertical air shower, for different primary species as predicted by Sibyll~2.3d~\cite{Riehn:2019jet}, together with the corresponding ratios relative to proton primaries. The spectra peak at $E_\mu \approx 1.5$--2\,GeV and fall steeply toward higher energies. Heavier nuclei, such as iron, produce significantly more muons than lighter primaries. Above $E_\mu = 1$\,GeV, iron showers contain about 60\% more muons than proton showers at all energies considered. In the differential spectrum, the difference grows with the muon energy, from up to 30\% at $E_\mu = 0.1$\,GeV and 45\% at $E_\mu = 1$\,GeV to a factor of about 2 at $E_\mu = 1$\,TeV. Only when the muon energy approaches the energy per nucleon the ratio decreases again, e.g.\ above a few TeV for iron at $E_0 = 10^6$\,GeV, where $E_0/A \approx 18$\,TeV. Intermediate-mass nuclei, such as helium and oxygen, yield muon numbers between those of proton and iron primaries. The muon content thus exhibits a strong mass dependence, in particular at high muon energies, so that the predicted number of high-energy muons depends more strongly on the assumed cosmic-ray composition. A detailed study can be found in Ref.~\cite{Flaggs:2023exc}.

Since the primary particle type is difficult to determine on an event-by-event basis, experimental results are typically interpreted in terms of a mixed cosmic-ray composition. Although the composition is relatively well constrained by direct measurements up to about $E_0 = 10^5$\,GeV, it becomes increasingly uncertain at higher energies, where different models begin to diverge. A variety of composition models has been developed, ranging from phenomenological descriptions of cosmic-ray sources to data-driven parameterizations. Throughout this work, we use the Global Spline Fit 2026 (GSF)~\cite{fedynitch2026globalsplinefitunified}, a data-driven parameterization that combines measurements from multiple experiments and, unlike phenomenological models, does not rely on assumptions about cosmic-ray sources or propagation. GSF yields a mixed composition and provides the uncertainties of the elemental fractions as a function of energy, which we propagate to all model predictions. Above about $E_0 = 2\times10^8$\,GeV, the composition is inferred from the depth of the shower maximum measured by the Pierre Auger Observatory, whose interpretation depends on the hadronic interaction model. We use the default GSF model, as described in Ref.~\cite{fedynitch2026globalsplinefitunified}, which combines the interpretations with Sibyll~2.3e and EPOS-LHC-R with equal weights and includes the difference between them in the uncertainty. The uncertainties of the mass fractions are therefore largest at $E_0 = 10^9$\,GeV (up to 0.13, compared to at most 0.05 at lower energies), which leads to the larger error bars of the GSF-weighted averages at this energy. As a cross-check, we repeat the analysis with the Hillas–Gaisser model (H3a)~\cite{Gaisser:2011klf}, which predicts a relatively heavy composition at $E_0 = 10^9$\,GeV, and the Gaisser–Stanev–Tilav model (GST)~\cite{Gaisser:2013bla}, which favors a proton-rich composition at the highest energies. At $E_0 = 10^9$\,GeV, where the three composition models differ most, their mean logarithmic mass is $\langle\ln A\rangle \approx 0.8$ for GST (81\% protons and 19\% iron), 1.8 for GSF (34\% protons and 18\% iron), and 2.9 for H3a (10\% protons and 45\% iron). The differences between the hadronic interaction models change only marginally with the assumed composition.

\subsection{Hadronic Interaction Models}

While the assumed cosmic-ray mass composition is relevant for predictions of different muon observables, the hadronic interaction models determine the muon production for individual primary species. To assess model differences, we compare predictions from seven hadronic interaction models. A comprehensive review of these models is presented in Ref.~\cite{Albrecht:2025kbb}. The number of muons in an air shower generally depends on the fraction of energy that remains in the hadronic cascade in each interaction, rather than being transferred to the electromagnetic cascade via neutral pions~\cite{Matthews:2005sd}. The models differ in several ingredients that affect this fraction. Sibyll~2.1~\cite{Ahn:2009wx} was tuned to accelerator data before the start of the LHC. Its successor Sibyll~2.3d~\cite{Riehn:2019jet} is tuned to LHC data and, to describe fixed-target data, includes an enhanced production of forward $\rho^0$ mesons in pion interactions and of baryon-antibaryon pairs. The more recent Sibyll~2.3e~\cite{CORSIKA_v78010} differs from Sibyll~2.3d only by the correction of an asymmetry issue. QGSJet-II-04~\cite{Ostapchenko:2010vb,Ostapchenko:2013pia,Ostapchenko:2005nj} was tuned to early LHC data and includes an improved treatment of charge-exchange processes in pion interactions, which also enhances the forward $\rho^0$ production. Its successor QGSJet-III~\cite{Ostapchenko:2024jsg,Ostapchenko:2024myl} revises the perturbative description and the hadronization. EPOS-LHC~\cite{Pierog:2013ria} is tuned to LHC data and, unlike the other models, includes collective effects through a core-corona approach, in which the dense core of a collision hadronizes statistically, which changes the yields of baryons and strange particles. A recent update, EPOS-LHC-R~\cite{Pierog:2025ixr}, includes hadronic rescattering and a revised treatment of resonance decays, which increase the muon number, and a lower proton-air cross section and higher elasticity based on recent LHC data, which shift the shower maximum deeper. Finally, Sibyll$^\bigstar$~\cite{Riehn:2024prp} is a set of phenomenological variants of Sibyll~2.3d that increase the muon number by enhancing the production of $\rho^0$ mesons, baryon-antibaryon pairs, or kaons further, beyond the values of Sibyll~2.3d. These ad-hoc modifications increase the fraction of energy that remains in the hadronic cascade and remain compatible with accelerator measurements, including LHC and fixed-target data, while the depth of the shower maximum remains almost unchanged. We use the mixed variant, which combines enhanced $\rho^0$ and baryon-antibaryon production, and increases the muon number most strongly. We refer to all models except Sibyll~2.1 as post-LHC models, since they are tuned to or compatible with LHC data.

Figure~\ref{fig:muon_spectrum} (right) shows the mean muon energy spectra for vertical air showers obtained with these models, assuming the GSF mass fractions. The differences between the models are largest at low muon energies, where Sibyll$^\bigstar$ predicts the most and Sibyll~2.1 the fewest muons, a spread of up to about 45 percentage points below $E_\mu = 10$\,GeV. Above about $E_\mu = 100$\,GeV, most models agree within about 10\%. For EPOS-LHC and QGSJet-II-04, the difference with respect to Sibyll~2.3d changes sign with the muon energy. EPOS-LHC predicts more low-energy and fewer high-energy muons, QGSJet-II-04 the opposite. The excess of Sibyll$^\bigstar$ increases with the primary energy, since its modifications scale with interaction energy~\cite{Riehn:2024prp}.

\begin{figure*}[!t]
\centering
\includegraphics[width=\textwidth]{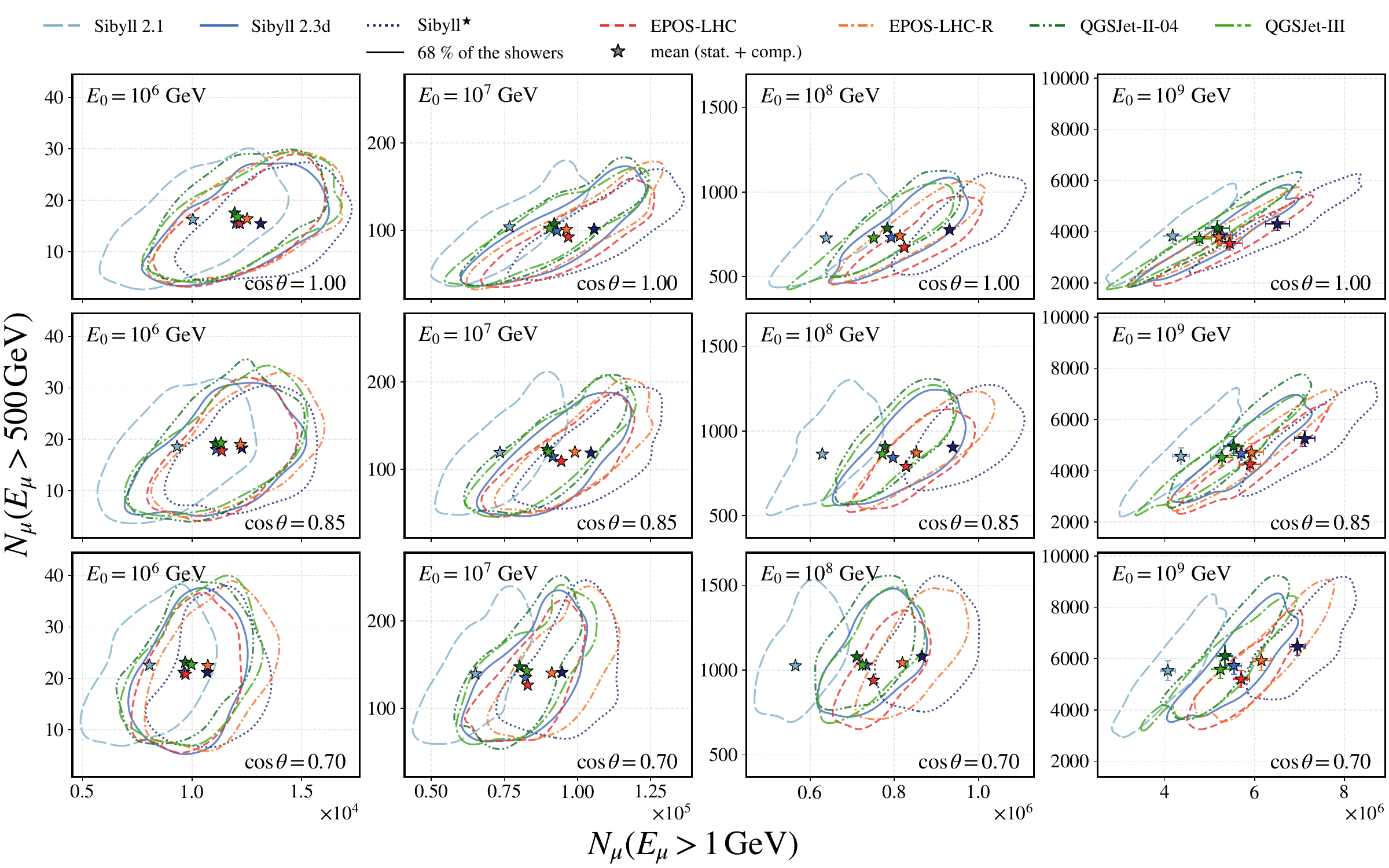}
\caption{68.3\% contours, derived from kernel density estimation, of the number of muons at ground with energies $E_\mu > 500\,\mathrm{GeV}$ versus the number of muons with $E_\mu > 1\,\mathrm{GeV}$, per simulated air shower, for the different hadronic interaction models. The shower distributions are weighted according to the GSF 2026 composition. The markers show the GSF-weighted mean of each model. Their error bars combine the statistical uncertainty of the simulations and the uncertainty of the GSF composition fractions, and are mostly smaller than the markers. Shown are four primary energies and $\cos\theta = 1.00$ (top), $0.85$ (middle) and $0.70$ (bottom).
}
\label{fig:contour_GSF}
\end{figure*}

\begin{figure*}[!t]
\centering
\includegraphics[width=\textwidth]{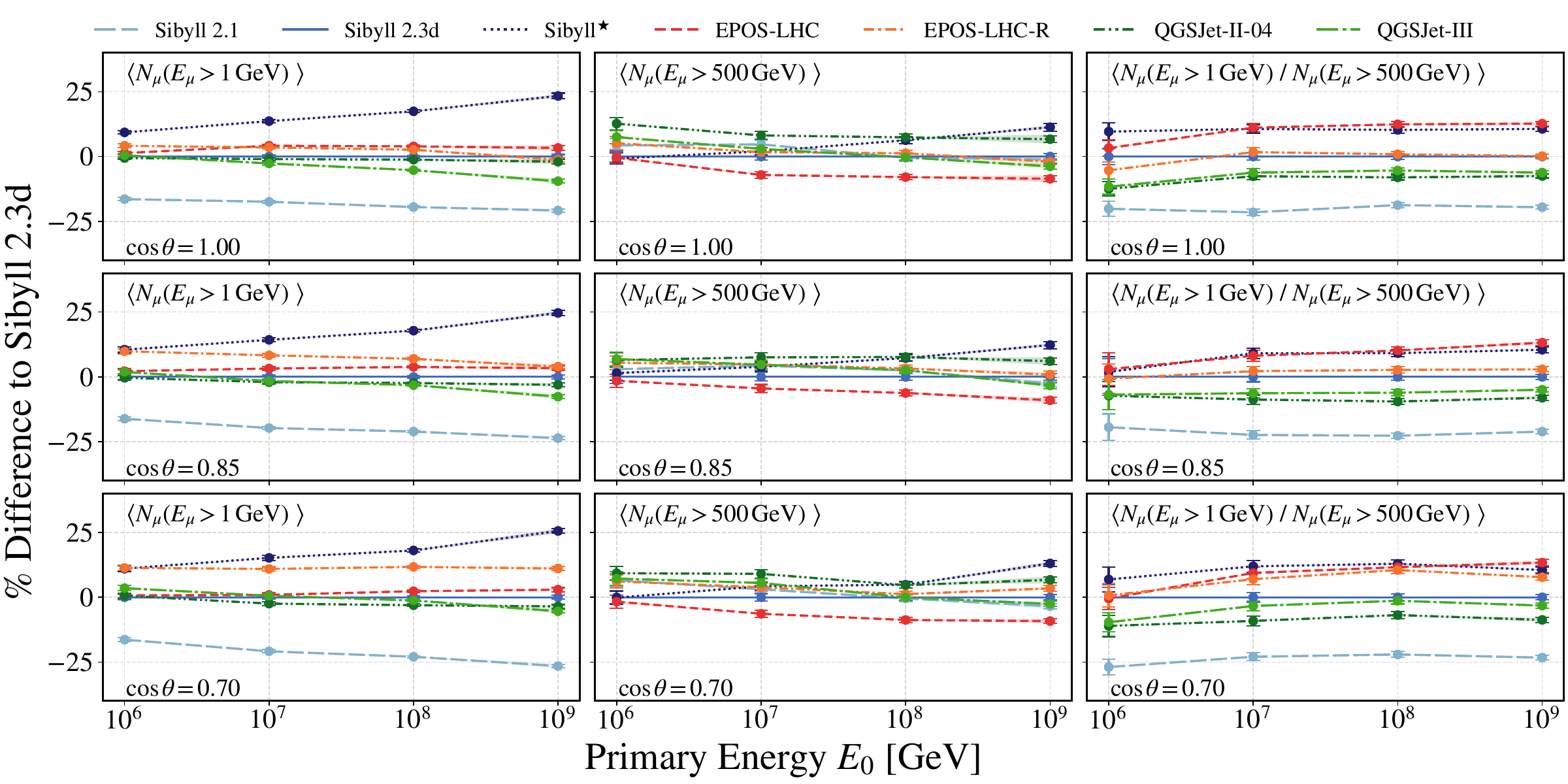}
\caption{Differences of hadronic interaction models with respect to Sibyll~2.3d in the average muon number at the ground with $E_\mu>1$\,GeV (left) and $E_\mu>500$\,GeV (center) and the ratio of low-energy to high-energy muons, computed per shower (right), weighted according to the GSF composition model. Error bars show the statistical uncertainty of the simulations. Shaded bands show the uncertainty of the GSF composition, propagated to the difference. Since both models are weighted with the same composition, this uncertainty largely cancels and the bands are barely visible. The distributions are shown for $\cos\theta = 1.00$ (top row), $\cos\theta = 0.85$ (middle row) and $\cos\theta = 0.70$ (bottom row).}
\label{fig:diff_ratio_percent}
\end{figure*}

\subsection{Low- and High-Energy Muon Numbers}

IceCube does not measure the muon energy spectrum directly. Instead, its two detector components measure muons above an energy threshold. We approximate the low-energy muons measured with surface arrays such as IceTop by the number of muons with $E_\mu>1\,\mathrm{GeV}$, $N_\mu^\mathrm{GeV}$. For the high-energy muons with $E_\mu>500\,\mathrm{GeV}$, $N_\mu^\mathrm{TeV}$, the threshold corresponds approximately to the energy required to reach the in-ice detector. We refer to them as low-energy and high-energy muons, and the superscript TeV indicates the energy scale of the latter. Because of the steeply falling spectrum, $N_\mu^\mathrm{TeV}$ amounts to only about 0.1\% of $N_\mu^\mathrm{GeV}$, e.g.\ about 10 compared to about $10^4$ muons for a vertical proton shower at $E_0 = 10^6$\,GeV. As seen in Fig.~\ref{fig:muon_spectrum}, the model differences are largest for the low-energy muons. Both muon numbers are determined for each simulated shower. Unless stated otherwise, the muon numbers, their ratio, and the model differences given in the following refer to averages over the simulated showers, weighted according to the GSF composition. For an observable $Q$, the prediction of a model is $\langle Q\rangle = \sum_i f_i\,\langle Q\rangle_i$, where the index $i$ runs over the four primaries (proton, helium, oxygen, and iron), $f_i$ are their GSF fractions, and $\langle Q\rangle_i$ is the average of $Q$ over the simulated showers of primary $i$.

Figure~\ref{fig:contour_GSF} shows the 68.3\% contours of the distribution of $N_\mu^\mathrm{TeV}$ versus $N_\mu^\mathrm{GeV}$ of the simulated air showers, obtained with a Gaussian kernel density estimation with the bandwidth given by Scott's rule~\cite{Scott:1992}. The muons are counted at ground regardless of their distance from the shower axis, and the different primary particles are weighted according to the GSF model. The markers indicate the GSF-weighted mean of each model. Their error bars combine the statistical uncertainty of the simulations and the uncertainty of the GSF mass fractions and are mostly smaller than the markers. The separation between the contours increases with energy, because the relative differences between the models grow, as quantified below. With increasing zenith angle, the contours also move apart slightly along the low-energy muon axis, but hardly along the high-energy muon axis.
The average relative differences between hadronic interaction models for the numbers of low-energy and high-energy muons are shown in Fig.~\ref{fig:diff_ratio_percent} (left and center panels). The shaded bands represent the uncertainties arising from the mass composition in the GSF model, which are small for the differences between models, since a change in the composition affects all models in the same way. The error bars indicate the statistical uncertainties of the simulations. Using the H3a or GST mass composition instead of GSF changes the model differences with respect to Sibyll~2.3d by at most about 2 percentage points in the muon numbers up to $E_0 = 10^8$\,GeV, and by up to 6 percentage points at $E_0 = 10^9$\,GeV. At this energy, relative to GSF, the absolute low-energy muon number of Sibyll~2.3d for $\cos\theta = 0.85$ shifts by $-8\%$ (GST) and $+10\%$ (H3a), and the high-energy muon number by $-13\%$ and $+17\%$, respectively. The model differences change much less and are therefore robust against the assumed composition.

We define the model spread as the difference between the largest and the smallest prediction, relative to Sibyll~2.3d. For low-energy muons, the model spread ranges from about 30\% at $E_0 = 10^6$\,GeV to about 50\% at $E_0 = 10^9$\,GeV for $\cos\theta = 0.85$ and 0.70. In particular, Sibyll~2.1 and Sibyll$^\bigstar$ predict substantially different muon numbers, whereas the remaining models typically differ by less than 20\%. For high-energy muons, the model differences are considerably smaller. The model spread reaches about 20\% only at $E_0 = 10^9$\,GeV, and no model deviates from Sibyll~2.3d by more than about 13\%.

The larger model differences for low-energy muons can be understood in the Heitler-Matthews picture of the hadronic cascade~\cite{Matthews:2005sd}, which assumes that each hadronic interaction produces only pions, $N_\mathrm{ch}$ charged and $N_\mathrm{ch}/2$ neutral ones. In each generation, the energy per pion decreases by a factor of about $3N_\mathrm{ch}/2 \approx 15$. The cascade therefore passes through $n \approx \ln(E_0/\xi_c^\pi)/\ln(3N_\mathrm{ch}/2) \approx 4$ generations for a primary energy of $E_0 = 10^6$\,GeV and about 7 generations for $E_0 = 10^9$\,GeV, before the pions reach the critical energy $\xi_c^\pi \approx 20$\,GeV and decay rather than interact. With an interaction length of about 120\,g/cm$^2$, the atmosphere above the detector, about 700\,g/cm$^2$ for vertical showers and 1000\,g/cm$^2$ for $\cos\theta = 0.70$, corresponds to about 6--8 interaction lengths. Since each generation corresponds to about one interaction length, this is comparable to the number of generations, so that at the highest energies vertical showers are not fully developed at ground level. Muons with $E_\mu > 500$\,GeV originate from pions of even higher energies, which are produced only in the first three (at $E_0 = 10^6$\,GeV) to five (at $E_0 = 10^9$\,GeV) generations. They are therefore mainly sensitive to differences in the early, highest-energy interactions. Low-energy muons, in contrast, are produced in the later stages of the cascade, so that small differences in the particle production of the individual interactions, e.g.\ in the fraction of energy that remains in the hadronic cascade, accumulate over all generations and can be observed mainly in the low-energy muon number. The Pierre Auger Observatory measures showers of higher energies and with a larger atmospheric depth above the detector. In these showers, the cascade passes through more generations before reaching the ground, so that small deviations in each interaction add up to a larger difference. This agrees with the interpretation of the muon-number fluctuations measured by the Pierre Auger Observatory, which indicate that the muon deficit in the simulations arises from small deviations over many generations rather than from the first interaction~\cite{PierreAuger:2021qsd}. With only a few generations above the detector, a comparison of the low- and high-energy muon numbers measured in IceCube can test whether the muon deficit is already present in the first interactions.

From vertical showers to $\cos\theta = 0.70$, the high-energy muon number increases by about 40\% (about 50\% at $E_0 = 10^9$\,GeV) for all models, since the showers develop higher in the atmosphere, where the air is thinner and high-energy pions and kaons decay more often before interacting. This increase refers to a fixed energy threshold of 500\,GeV at ground. For an in-ice detector, the threshold increases with the slant depth in ice, from about 500\,GeV for vertical showers to about 700\,GeV for $\cos\theta = 0.70$, whereas the threshold of a surface array does not depend on the zenith angle. With this zenith-dependent threshold, the number of high-energy muons reaching the detector decreases by about 20\% from vertical showers to $\cos\theta = 0.70$, but the model differences change by less than 1 percentage point (Sec.~\ref{sec:sep_sys}). The model differences also depend only weakly on the zenith angle in general. At $E_0 = 10^9$\,GeV, the spread of the low-energy muon number increases only from 44\% for vertical showers to 52\% for $\cos\theta = 0.70$, and that of the high-energy muon number from 20\% to 22\%.

Inclined showers traverse a larger atmospheric depth before reaching the observation level. Showers that develop early therefore lose a larger fraction of their muons through decay and energy loss on the longer path, whereas for showers that develop deep, part of the muon production lies below the observation level for vertical showers. Among the models, Sibyll~2.1, which produces its muons highest in the atmosphere, loses most, and EPOS-LHC-R, which produces them deepest (Sec.~\ref{sec:long}), gains most relative to the other models, so that the spread between the models increases slightly. At $E_0 = 10^9$\,GeV, the excess of low-energy muons of EPOS-LHC-R relative to Sibyll~2.3d vanishes for vertical showers, but remains at about 11\% for $\cos\theta = 0.70$. QGSJet-III, with the second-deepest muon production, shows a weaker zenith dependence. For the same reason, the dependence on the primary mass decreases with the zenith angle. The iron-to-proton ratio of the low-energy muon number decreases from about 1.6 for vertical showers and 1.5 for $\cos\theta = 0.85$ to about 1.4 for $\cos\theta = 0.70$, since iron showers develop higher in the atmosphere, whereas proton showers are still close to their maximum muon number at the observation level.

IceTop has previously measured the muon density at a fixed lateral distance of 600 or 800\,m instead of the total number of ground-level muons~\cite{IceCubeCollaboration:2022tla}. At these distances, the model differences for the Sibyll models, EPOS-LHC, and QGSJet-II-04 change by at most 3 percentage points, and the dependence on the primary mass is even stronger (iron-to-proton ratio of up to about 2 instead of 1.5 for $\cos\theta = 0.85$). For EPOS-LHC-R and QGSJet-III, however, which predict steeper lateral distributions (Sec.~\ref{sec:lat}), the muon excess is concentrated near the shower axis. At 800\,m, EPOS-LHC-R predicts about 10\% fewer muons than Sibyll~2.3d at $E_0 = 10^9$\,GeV and $\cos\theta = 0.85$, compared to about 4\% more in the total number.

The ratio of low-energy to high-energy muons reflects how steeply the muon energy spectrum falls between $E_\mu =$ 1\,GeV and 500\,GeV. It is computed for each simulated shower and then averaged over the showers. Both muon numbers increase with the primary energy almost in the same way, $\langle N_\mu\rangle \propto E_0^{\beta}$ with $\beta \approx 0.91$ ($N_\mu^\mathrm{GeV}$) and 0.82 ($N_\mu^\mathrm{TeV}$). Therefore, the uncertainty of the reconstructed primary energy largely cancels in the ratio (Sec.~\ref{sec:sep_sys}). 

The right panel of Fig.~\ref{fig:diff_ratio_percent} shows the model differences for this ratio. Above $E_0 = 10^7$\,GeV, they stay approximately constant with energy. At $E_0 = 10^6$\,GeV, a shower contains only about 10--25 high-energy muons, so that the ratio fluctuates strongly from shower to shower and its average has a statistical uncertainty of up to 5\%. Compared to Sibyll~2.3d, Sibyll~2.1 and the QGSJet models predict lower ratios, while EPOS-LHC and Sibyll$^\bigstar$ predict higher ones. The largest difference between two models is found between Sibyll~2.1 and EPOS-LHC, about 49\% for $\cos\theta = 0.70$.

The models differ from Sibyll~2.3d in two ways. In the first case, both muon numbers shift in the same direction. This applies to Sibyll$^\bigstar$ and EPOS-LHC-R, whose high-energy muon number changes less than the low-energy one, and to Sibyll~2.1, whose high-energy muon number barely changes. Such a pattern is expected if the models differ in the particle production in every interaction, so that the differences accumulate over the generations. The ratio then changes little: EPOS-LHC-R, for instance, predicts up to about 11\% more low-energy muons than Sibyll~2.3d, but a similar ratio. The kaon-enhanced variant of Sibyll$^\bigstar$ (simulated for $\cos\theta = 0.85$ up to $E_0 = 10^8$\,GeV) increases both muon numbers by about 5\% and leaves their ratio almost unchanged, whereas the mixed variant increases the low-energy muon number by about 18\% and the high-energy one by only 7\%. Since kaon decays contribute more to high-energy muons, the two modifications leave different patterns in the two muon numbers. In the second case, the two muon numbers shift in opposite directions, and the models differ in the shape of the muon energy spectrum rather than in the overall number of muons. This applies to EPOS-LHC and QGSJet-II-04: EPOS-LHC predicts more low-energy but fewer high-energy muons than QGSJet-II-04, so that their ratios differ by about 20\%. QGSJet-III fits neither case, since the direction of its differences changes with primary energy. The ratio and the low-energy muon number therefore provide complementary information, and only a measurement of both can distinguish the two cases. Whether these differences can be resolved experimentally is discussed in Sec.~\ref{sec:modelsep}.

At higher primary energies, the Pierre Auger Observatory finds that the hadronic signal at 1000\,m has to be rescaled more for showers with zenith angles of about $28^\circ$ than of about $55^\circ$ to describe the data~\cite{PierreAuger:2025eiw}. This suggests that the muon energy spectra of current models, including EPOS-LHC-R, QGSJet-III and Sibyll~2.3e, are too hard at GeV muon energies. In contrast, KASCADE-Grande, located near sea level at an atmospheric depth of about 1020\,g/cm$^2$, found that the number of muons above 230\,MeV decreases more slowly with the zenith angle than predicted by post-LHC models, i.e.\ a larger attenuation length in the atmosphere~\cite{KASCADE-Grande:2017wfe, KASCADEGrande:2021lvu}. This could imply that the muon energy spectrum is harder in data than in simulations. Both results infer the shape of the muon energy spectrum only indirectly, from the zenith-angle dependence of the low-energy muon number, which also depends on the longitudinal shower development. A simultaneous measurement of low- and high-energy muons in the primary energy range of KASCADE-Grande could show whether the mismodeling also extends to TeV muons.

\section{Longitudinal Distribution} 
\label{sec:long}

The muon production depth (MPD) is the slant depth along the shower axis, measured from the top of the atmosphere, at which a muon is produced, i.e.\ at which its parent meson decays. Since most muons originate from the decay of charged pions and kaons, and these mesons decay predominantly once their energy has dropped to the critical energy, the distribution of production depths, $\mathrm{d}N_\mu/\mathrm{d}X$, traces the longitudinal development of the hadronic cascade. Its maximum indicates the depth at which most muons are produced and thus how early or late the hadronic cascade develops.

\begin{figure*}[t!]
\includegraphics[width=0.45\textwidth]{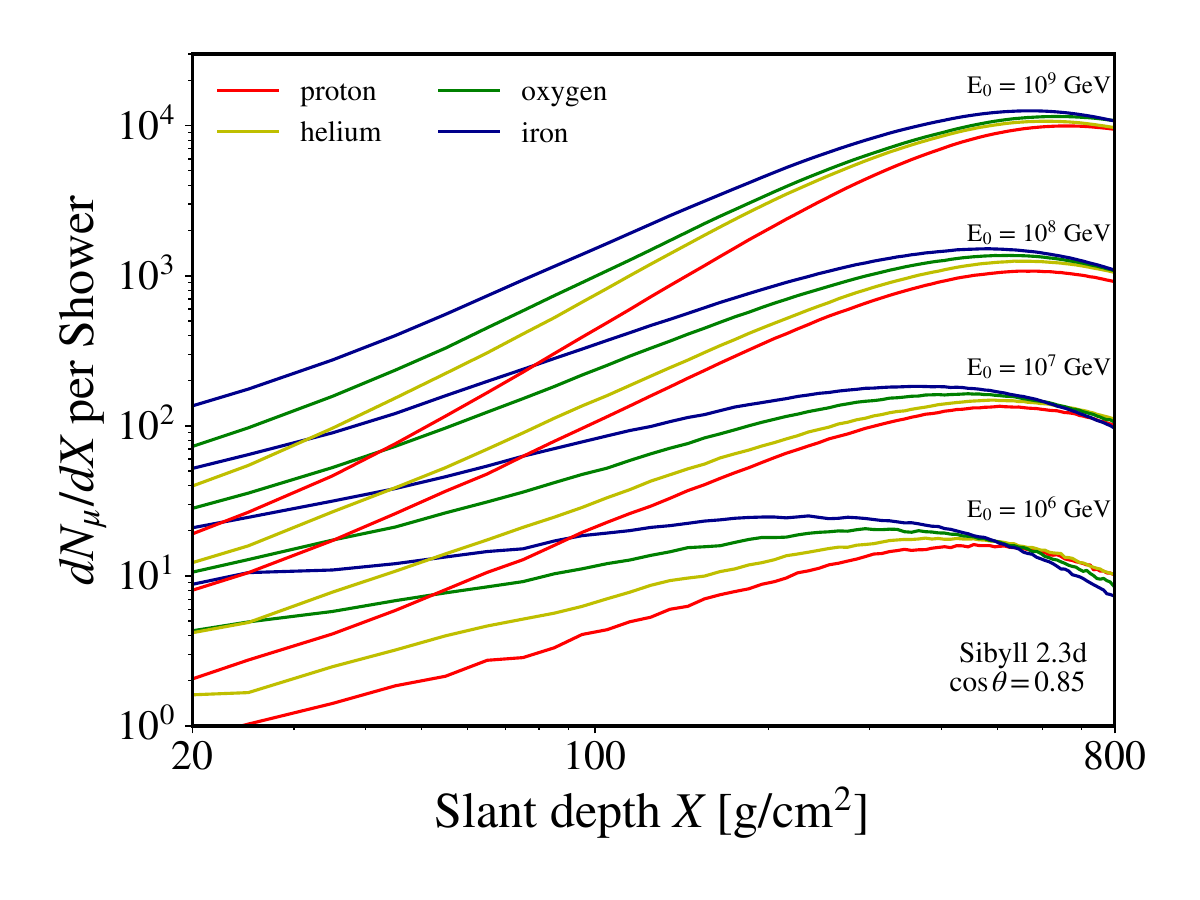}
\includegraphics[width=0.45\textwidth]{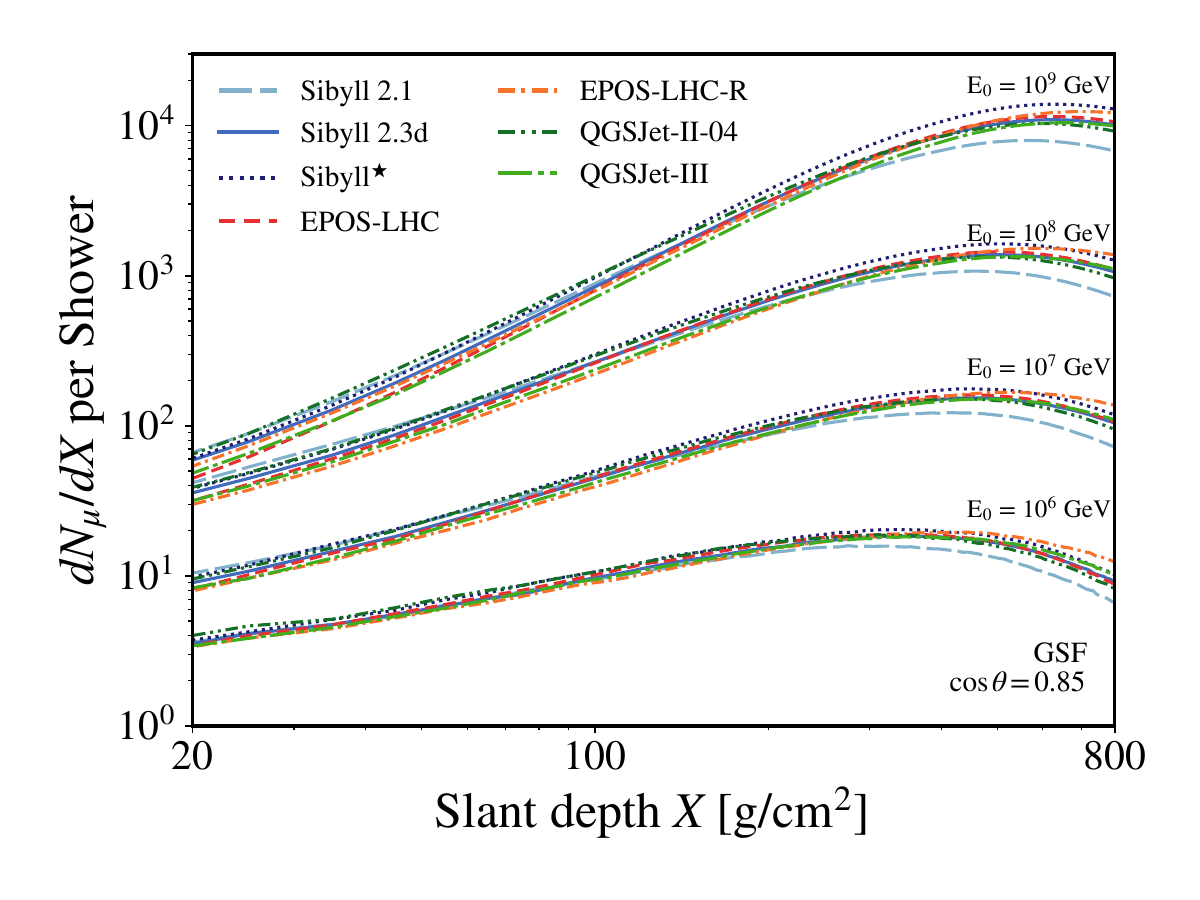}
\includegraphics[width=0.45\textwidth]{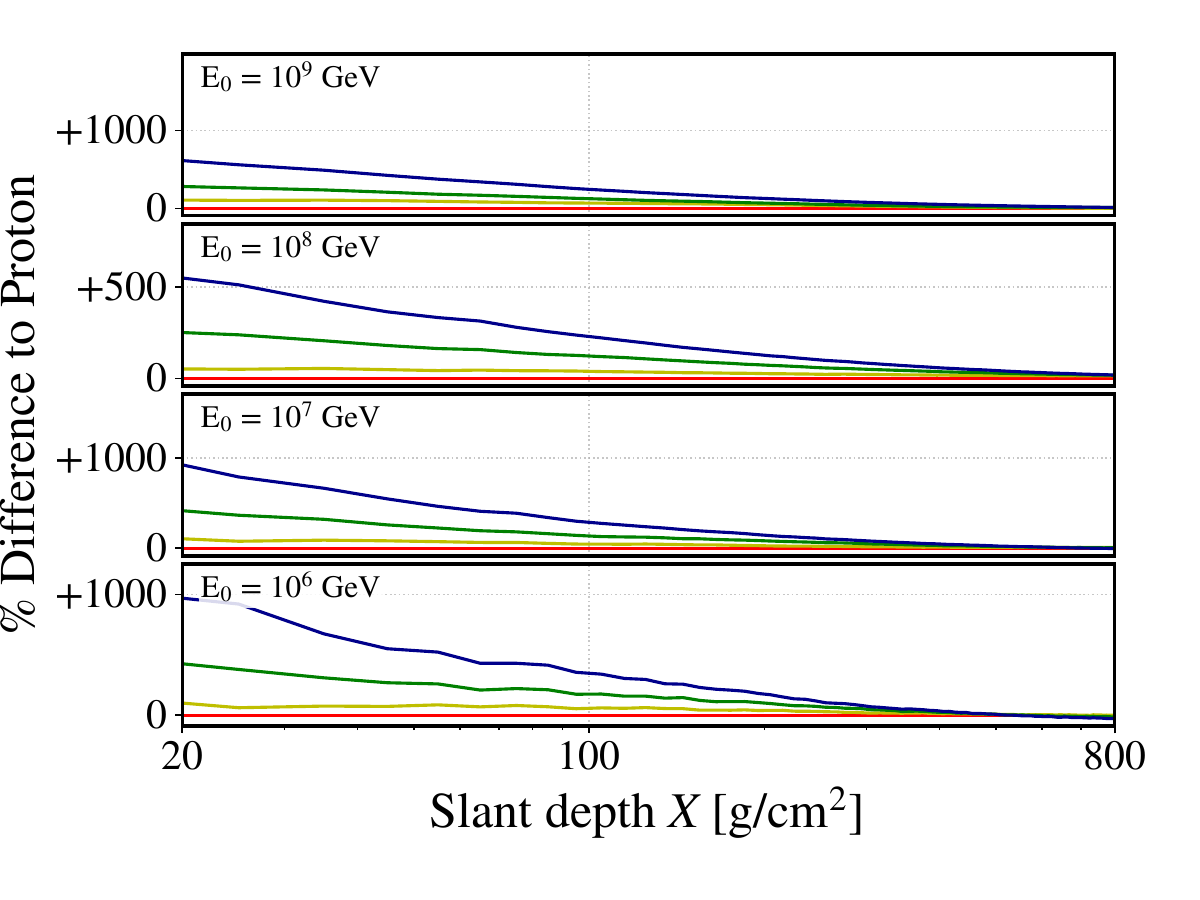}
\includegraphics[width=0.45\textwidth]{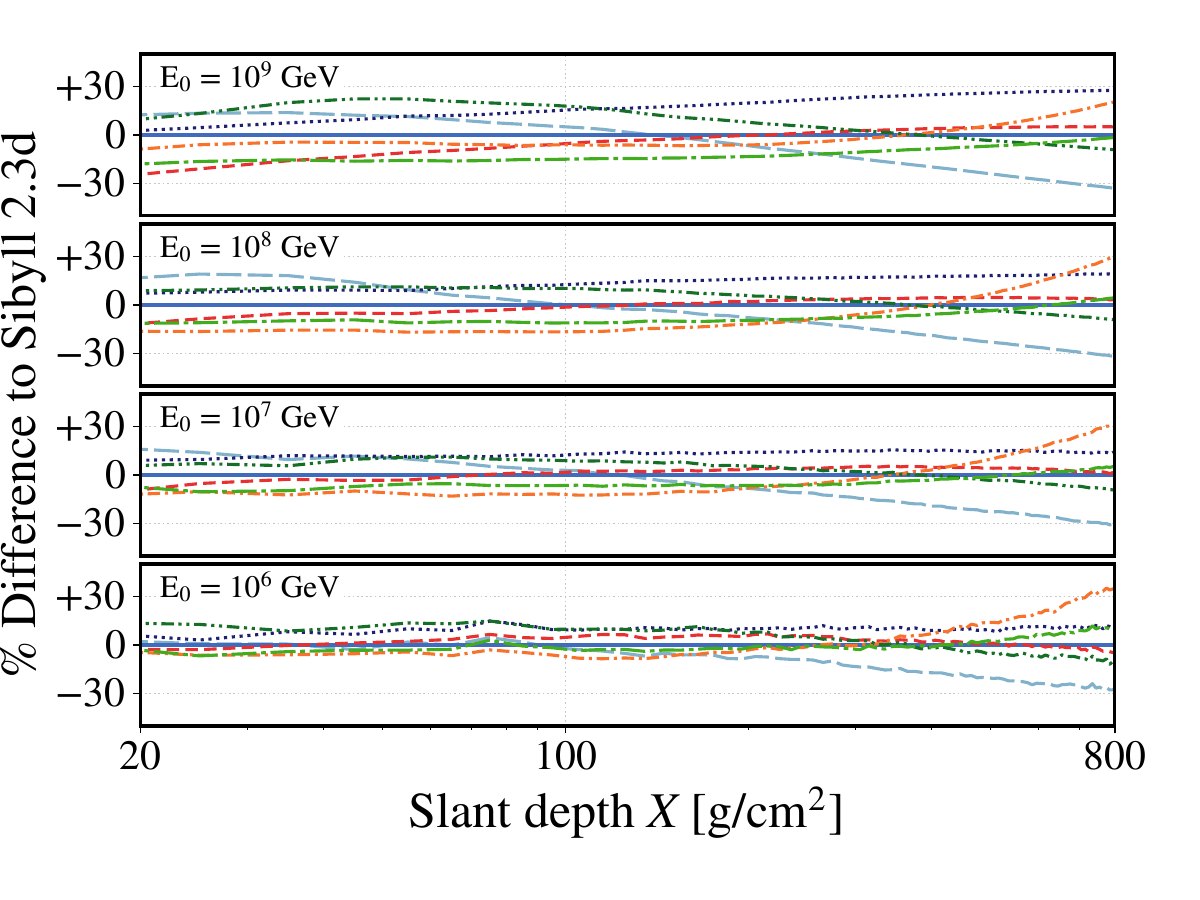}
\caption{Average apparent muon production depth distributions (top row) for showers with $X_\mu^\mathrm{max}$ located above ground, obtained from CORSIKA simulations for proton, helium, oxygen, and iron primaries at energies $E_0 = 10^6$, $10^7$, $10^8$, and $10^9$\,GeV with $\cos\theta = 0.85$. Left column: Distributions for different primary particles using Sibyll~2.3d, together with ratios relative to proton showers. Right column: Distributions for different hadronic interaction models weighted according to the primary mass fractions of the GSF composition model and the corresponding ratios relative to Sibyll~2.3d.}
\label{fig:MPD}
\end{figure*}

Two muon production depth distributions can be distinguished. The total distribution includes all muons produced in the shower, whereas the apparent distribution includes only the muons that reach the ground, here with $E_\mu > 1\,\mathrm{GeV}$. A ground-based detector can only measure the apparent distribution. The two differ because low-energy muons produced high in the atmosphere decay or lose their energy before reaching the ground. The maximum of the apparent distribution, the apparent maximum muon production depth $X_\mu^\mathrm{max}$, therefore lies deeper in the atmosphere than the maximum of the total distribution, and it depends on the energy threshold and on the zenith angle. In the following, we only use the apparent distribution. $X_\mu^\mathrm{max}$ can only be determined if it lies above the observation level, and only such showers are considered.

The Pierre Auger Observatory has measured the muon production depth using signals from surface detectors at large distances from the shower axis ($>1700\,\mathrm{m}$)~\cite{PierreAuger:2014zay}. No corresponding measurement has yet been reported by IceCube. A reconstruction method based on gradient-boosted decision trees, which also exploits detector signals closer to the shower axis, has recently been developed for the Pierre Auger Observatory~\cite{Kravka:2023tyf}. In simulations not including detector effects, the production depth of individual muons can be reconstructed with a resolution of about 80\,g/cm$^2$ for vertical showers and $X_\mu^\mathrm{max}$ with a resolution of about 30\,g/cm$^2$. Whether a similar resolution can be reached with IceTop has not yet been shown, and detector effects would degrade it in a real measurement. We therefore assume a conservative systematic uncertainty of 80\,g/cm$^2$ on $\langle X_\mu^\mathrm{max}\rangle$ (Sec.~\ref{sec:sep_sys}).

\subsection{Primary Particle}
Figure~\ref{fig:MPD} (left) shows the apparent muon production depth distributions for different primary masses, for $\cos\theta = 0.85$ and primary energies $E_0 = 10^6$, $10^7$, $10^8$, and $10^9\,\mathrm{GeV}$. Heavier nuclei interact earlier in the atmosphere, so that iron showers reach their maximum muon production at smaller depths than proton showers. This is already visible at small depths. At about 25\,g/cm$^2$, iron showers produce up to 10 times more muons than proton showers, and still up to 4 times more at about 100\,g/cm$^2$, compared to about 1.5 for the total number of muons at this zenith angle, since many proton showers have not yet started at these depths. With increasing primary energy, the maximum shifts deeper into the atmosphere, toward the detector.

Since we only consider showers with $X_\mu^{\mathrm{max}}$ above ground, the limited atmospheric depth introduces a mass-dependent selection. Showers of light primaries, which develop deeper, more often have their maximum below the detector, in particular at high energies and for nearly vertical showers. For $\cos\theta = 0.70$, the maximum lies above ground for at least 89\% of the proton showers and essentially all iron showers, so that the GSF-weighted $\langle\ln A\rangle$ of the selected sample increases by at most 0.07. For $\cos\theta = 0.85$, the selection becomes relevant at high energies. At $E_0 = 10^9$\,GeV, only 22\% of the proton showers have their maximum above ground for some models, compared to more than 90\% of the iron showers, so that $\langle\ln A\rangle$ of the selected showers increases by up to 0.8. For vertical showers, a substantial fraction of the showers has $X_\mu^{\mathrm{max}}$ below ground already at $E_0 = 10^8$\,GeV, and at $E_0 = 10^9$\,GeV none of the EPOS-LHC-R showers has its maximum above ground. A measurement of $X_\mu^{\mathrm{max}}$ should therefore be performed with $\cos\theta \lesssim 0.85$ up to $E_0 = 10^8$\,GeV and with $\cos\theta \approx 0.70$ at $E_0 = 10^9$\,GeV, while for vertical showers it is limited to energies up to about $E_0 = 10^7$\,GeV.

\subsection{Hadronic Interaction Models}

To study the differences between hadronic interaction models, Fig.~\ref{fig:MPD} (right) presents the corresponding apparent muon production depth distributions after weighting the primary mass composition according to the GSF composition model. The lower panels show the relative differences with respect to Sibyll~2.3d. The longitudinal profiles of the different interaction models differ by up to about 30\%, depending on the production depth. In particular, EPOS-LHC-R predicts fewer muons at the early stages of the shower development, by up to about 15\% at depths below 200\,g/cm$^2$ for $E_0 = 10^7$--$10^8$\,GeV, and more muons deeper in the atmosphere, by up to about 30\% at 700\,g/cm$^2$, consistent with its deeper $X_\mu^\mathrm{max}$. \mbox{QGSJet-II-04} shows the opposite behavior, with up to 20\% more muons at small depths and up to 8\% fewer at large depths, while QGSJet-III predicts up to 15\% fewer muons at the early stages at the highest energies. Sibyll~2.1 predicts more muons at the beginning of the shower development than Sibyll~2.3d above $E_0 = 10^6$\,GeV, and up to 30\% fewer muons at later stages of the cascade at all considered primary energies. Sibyll$^\bigstar$ yields the largest overall muon numbers, and its excess grows gradually with depth, i.e.\ it accumulates over the generations of the cascade, so that most of the additional muons are produced deep in the atmosphere. These differences are consistent with the muon numbers discussed in Sec.~\ref{sec:Nmu}. Since muons produced early in the shower reach the ground typically at high energies, the models with more muons at small depths, QGSJet-II-04 and Sibyll~2.1, predict relatively more high-energy muons, whereas EPOS-LHC-R and Sibyll$^\bigstar$, which produce more muons deeper in the atmosphere, mainly increase the number of low-energy muons.

\begin{figure*}[!t]
\centering
\includegraphics[width=\textwidth]{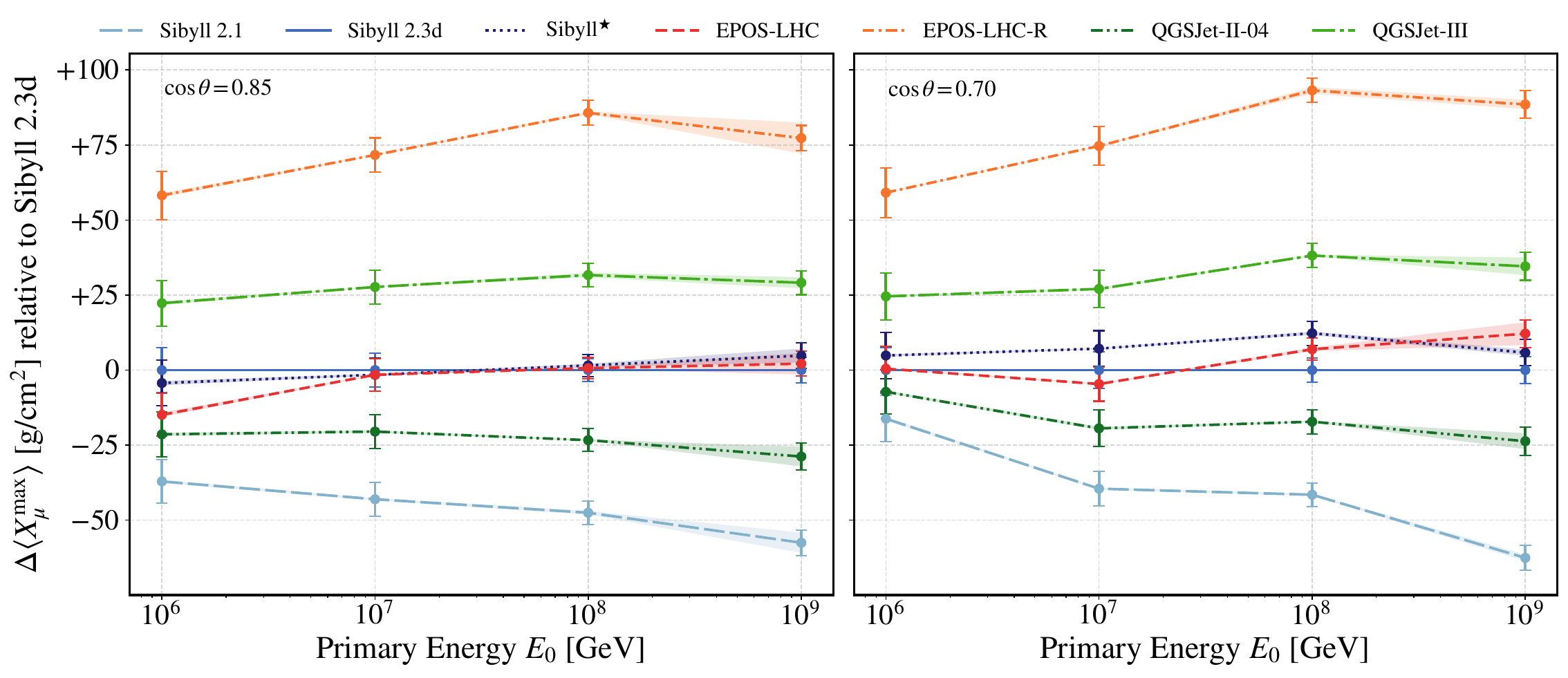}
\caption{Differences of hadronic interaction models with respect to Sibyll~2.3d in the average apparent maximum muon production depth, $\langle X_\mu^\mathrm{max}\rangle$, for showers where $X_\mu^\mathrm{max}$ is above ground. The error bars show the statistical uncertainty of the simulations. The shaded bands show the uncertainty of the GSF composition propagated to the difference, which largely cancels because both models are weighted with the same composition. Left: $\cos\theta = 0.85$. Right: $\cos\theta = 0.70$.}
\label{fig:mu_prod_depth_GSF}
\end{figure*}

\subsection{Apparent Maximum Muon Production Depth}

The full production depth distribution is difficult to measure, whereas its maximum is experimentally more accessible. In the following, we therefore focus on $X_\mu^{\mathrm{max}}$.

For the individual primaries, $\langle X_\mu^{\mathrm{max}}\rangle$ increases between $E_0 = 10^6$ and $10^9$\,GeV from about 430 to 660\,g/cm$^2$ for protons and from about 250 to 570\,g/cm$^2$ for iron (Sibyll~2.3d, $\cos\theta = 0.85$), i.e.\ the maximum of the muon production of iron showers lies 85--190\,g/cm$^2$ higher in the atmosphere, since heavier nuclei interact earlier (Fig.~\ref{fig:MPD}). Per shower, $X_\mu^{\mathrm{max}}$ fluctuates by about 70\,g/cm$^2$ for protons and 35\,g/cm$^2$ for iron at $E_0 = 10^8$\,GeV and $\cos\theta = 0.85$, depending on the model. These fluctuations arise from the depth of the first interaction and the subsequent shower development, and they are smaller for iron because of its larger cross section and higher multiplicity~\cite{Andringa:2011ik}.

The statistical uncertainty of the simulated GSF-weighted $\langle X_\mu^{\mathrm{max}}\rangle$ is at most about 6\,g/cm$^2$. The assumed mass composition has a larger effect on the absolute value. With H3a or GST instead of GSF, $\langle X_\mu^{\mathrm{max}}\rangle$ shifts by up to 15\,g/cm$^2$ for $E_0 \leq 10^8$\,GeV and up to about 35\,g/cm$^2$ at $E_0 = 10^9$\,GeV, to smaller depths for the heavier (H3a) and to larger depths for the lighter (GST) composition. The differences between the hadronic interaction models, however, change by at most 5\,g/cm$^2$ (14\,g/cm$^2$ at $E_0 = 10^9$\,GeV), so that, as for the muon numbers (Sec.~\ref{sec:Nmu}), they are robust against the assumed mass composition.

Figure~\ref{fig:mu_prod_depth_GSF} shows the differences in the GSF-weighted mean value, $\langle X_\mu^{\mathrm{max}} \rangle$, between the hadronic interaction models relative to Sibyll~2.3d for $\cos\theta = 0.85$ and $0.70$. The differences reach up to about 90\,g/cm$^2$, tend to increase with energy and are similar for both zenith angles. EPOS-LHC-R predicts the deepest $X_\mu^{\mathrm{max}}$, up to 90\,g/cm$^2$ deeper than Sibyll~2.3d, followed by QGSJet-III with up to 40\,g/cm$^2$. Sibyll~2.1 predicts the shallowest, i.e.\ its maximum of the muon production lies highest in the atmosphere, up to 60\,g/cm$^2$ above Sibyll~2.3d for $\cos\theta = 0.85$, followed by QGSJet-II-04 with up to 30\,g/cm$^2$. Sibyll$^\bigstar$ predicts the largest number of muons, but its $\langle X_\mu^{\mathrm{max}} \rangle$, like that of EPOS-LHC, lies within about 15\,g/cm$^2$ of that of Sibyll~2.3d.

$X_\mu^{\mathrm{max}}$ mainly reflects where the cascade develops, since a deeper first interaction shifts the whole muon production profile and thus $X_\mu^{\mathrm{max}}$ by about the same amount, whereas the muon numbers depend mainly on the fraction of energy that remains in the hadronic cascade in each interaction. Sibyll$^\bigstar$, whose modifications change only the type of the produced secondary particles but not the cross sections or the inelasticity~\cite{Riehn:2024prp}, therefore increases the number of muons without shifting $X_\mu^{\mathrm{max}}$. The deep $X_\mu^{\mathrm{max}}$ of EPOS-LHC-R, in contrast, is consistent with its lower proton-air cross section and higher elasticity~\cite{Pierog:2025ixr}.

\section{Lateral Distribution}
\label{sec:lat}
The lateral distribution describes how the ground-level muons spread around the shower axis. It determines how the model differences in the total muon number (Sec.~\ref{sec:Nmu}) translate into the density measured by a surface array at a fixed distance, and its slope is an additional potentially model-dependent observable. Only muons with $E_\mu > 1\,\mathrm{GeV}$ are considered. Since low-energy muons are more abundant at large lateral distances, this energy threshold mainly affects the density far from the shower axis. The distributions are given at ground level, without detector effects. 

\begin{figure*}[!t]
\includegraphics[width=0.45\textwidth]{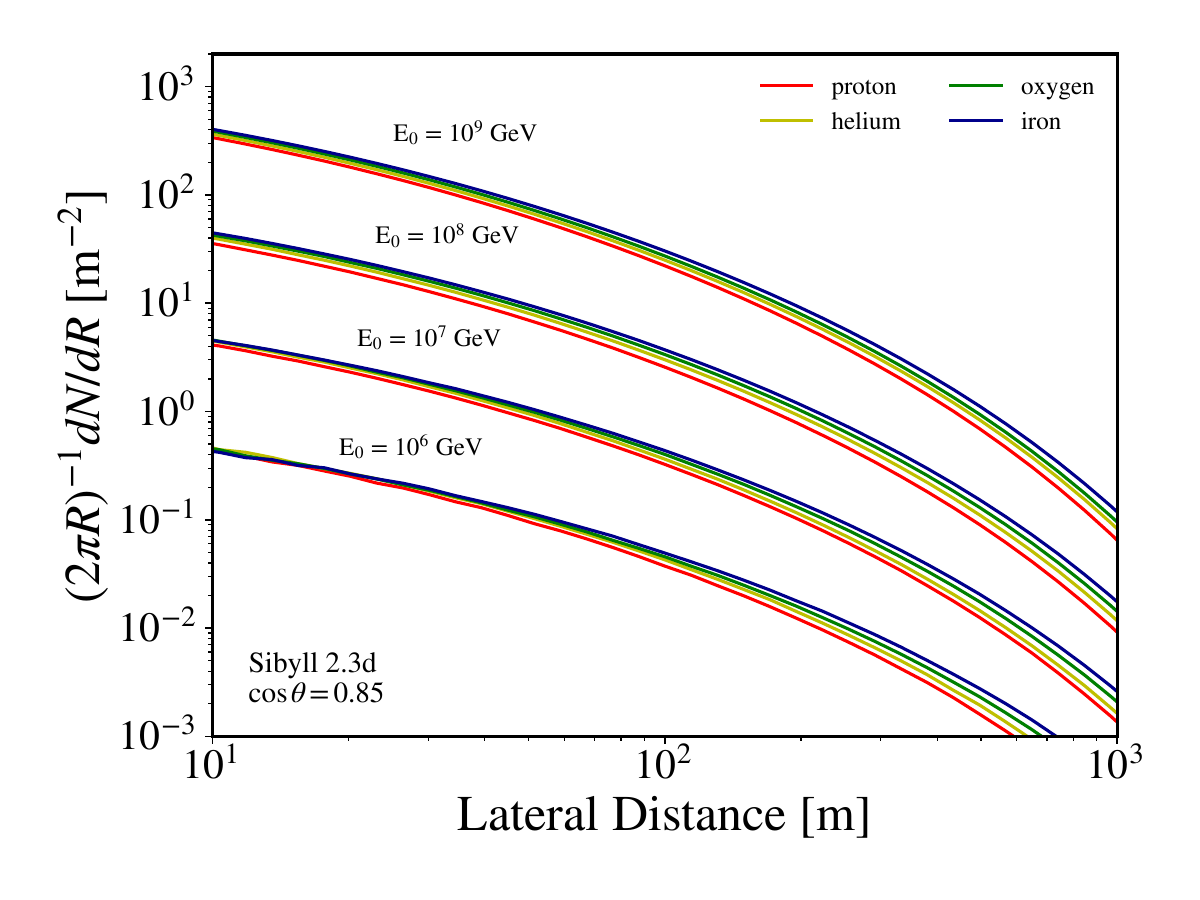}
\includegraphics[width=0.45\textwidth]{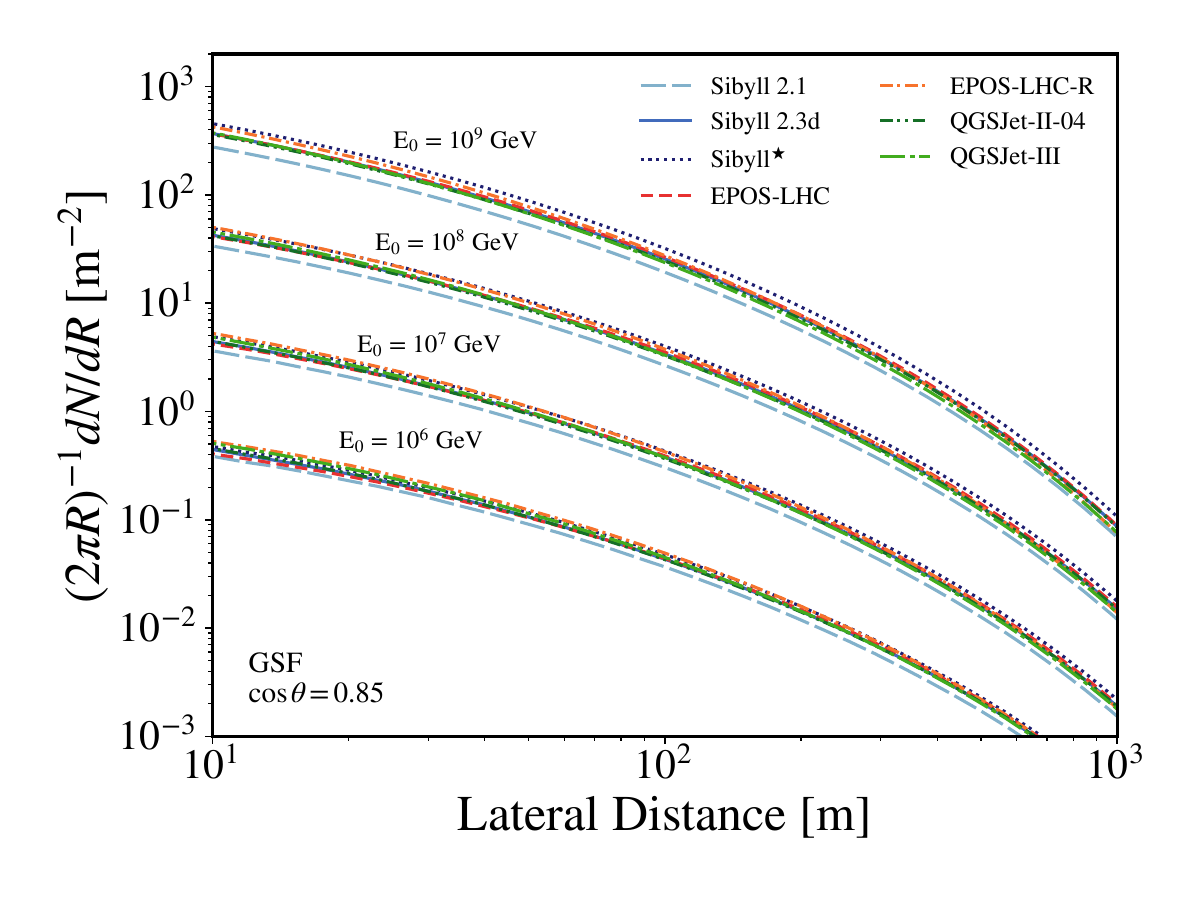}
\includegraphics[width=0.45\textwidth]{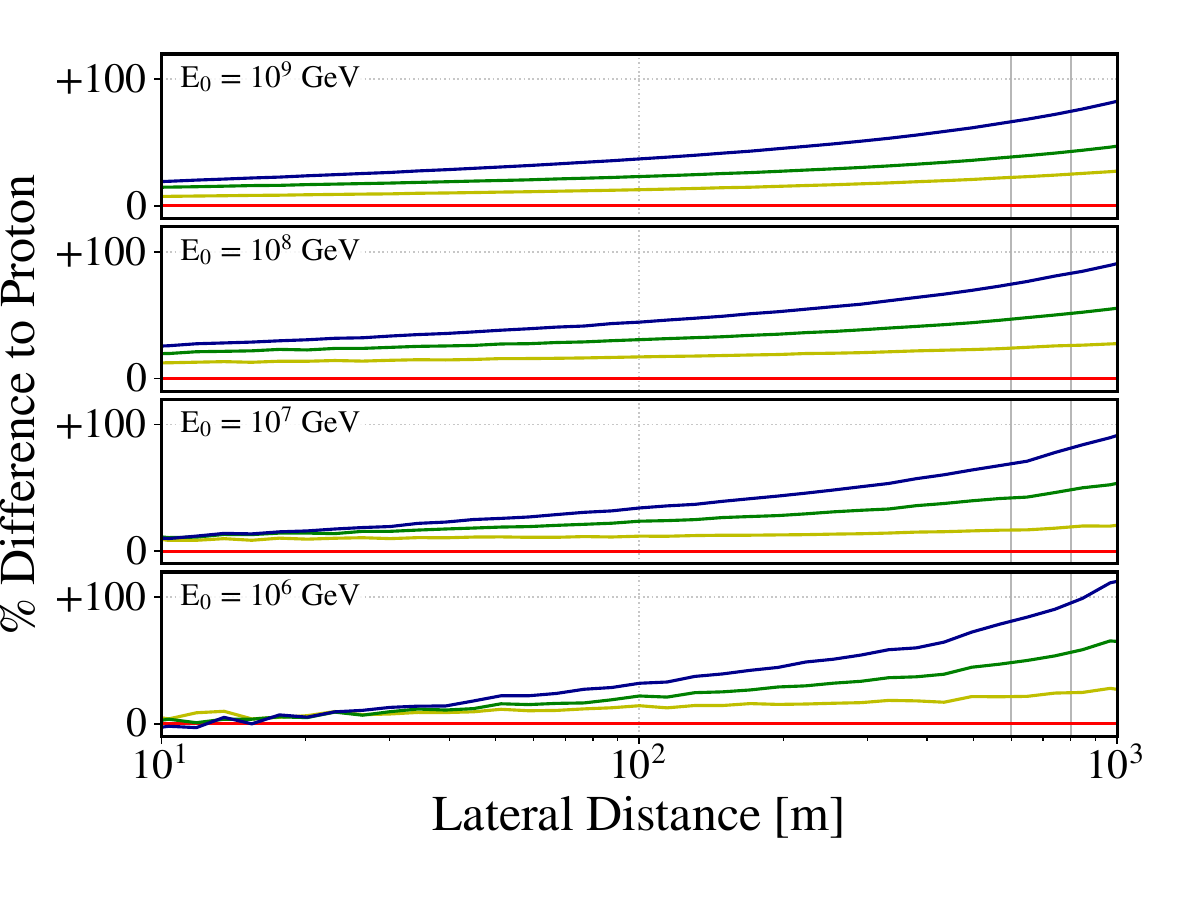}
\includegraphics[width=0.45\textwidth]{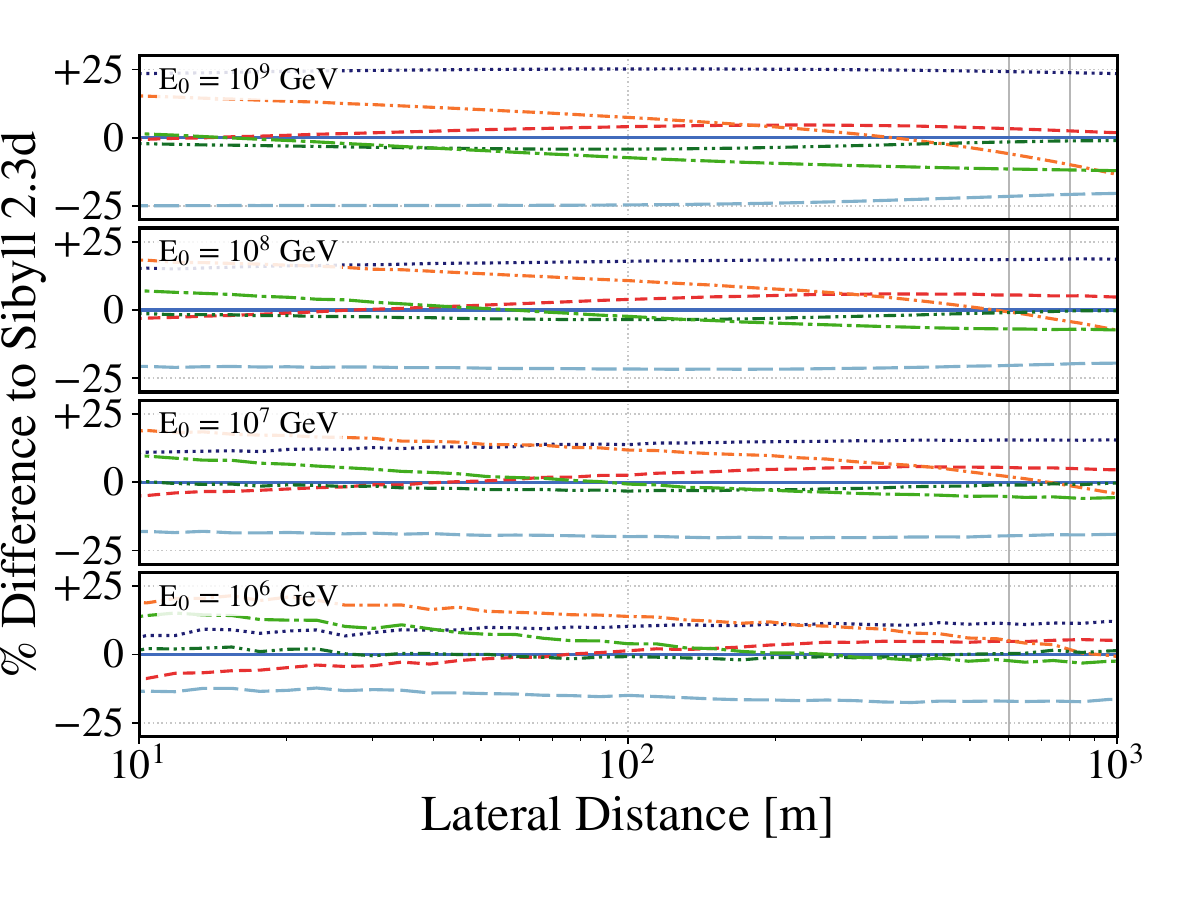}
\caption{Average muon density as a function of lateral distance to the shower axis obtained from CORSIKA simulations for proton, helium, oxygen, and iron primaries at energies $E_0 = 10^6$, $10^7$, $10^8$, and $10^9$\,GeV with $\cos\theta = 0.85$. Left column: Distributions for different primary particles using Sibyll~2.3d, together with ratios relative to proton showers. Right column: Distributions for different hadronic interaction models weighted according to the primary mass fractions of the GSF composition model and the corresponding ratios relative to Sibyll~2.3d.}
\label{fig:ldf}
\end{figure*}

\subsection{Primary Particle}
Figure~\ref{fig:ldf} (left) shows the average muon density as a function of the lateral distance from the shower axis for different primaries, using Sibyll~2.3d. Heavier primaries produce more muons at all distances, and the difference increases with the distance from the shower axis. The ratio of the iron to the proton density increases from about 1 within 10\,m of the axis to about 1.5 at 300\,m and up to about 2 at 800\,m, compared to about 1.5 for the total muon number (Sec.~\ref{sec:Nmu}), all for $\cos\theta = 0.85$. Measurements at large lateral distances are therefore particularly sensitive to the primary mass.

The lateral spread of the muons is determined by their energy, the transverse momentum $p_\mathrm{T}$ of their parent mesons, and by the distance $h$ between the production point and the ground. A muon of energy $E_\mu$ reaches the ground at a distance of roughly $r \approx (p_\mathrm{T}/E_\mu)\,h$ from the axis~\cite{Cazon:2022msf}. Showers initiated by heavy primaries typically produce lower-energy muons and develop higher in the atmosphere (Sec.~\ref{sec:long}), so the muons reach the ground farther from the axis. As a result, the lateral distributions of heavy primaries are flatter, i.e.\ their muon density decreases more slowly with the distance from the axis, as quantified by the slope parameter in Sec.~\ref{sec:lat_slope}. The median radius, which contains half of the muons at ground, is therefore up to 30\% larger for iron than for proton showers, with the largest difference at $E_0 = 10^6$\,GeV.

The primary energy mainly changes the normalization of the distribution, which scales with the muon number. Its effect on the shape is smaller. With increasing energy, the shower develops deeper in the atmosphere, closer to the detector, and the muons are more concentrated around the axis. The median radius decreases by about 30\% between $E_0 = 10^6$ and $10^9$\,GeV.

\subsection{Hadronic Interaction Models}
Figure~\ref{fig:ldf} (right) shows the GSF-weighted lateral distributions of the hadronic interaction models. The ratio panel (bottom) highlights the deviations relative to Sibyll~2.3d. 

The different Sibyll versions mainly exhibit an approximately constant shift in normalization, with Sibyll$^\bigstar$ predicting systematically higher and Sibyll~2.1 systematically lower muon densities, while preserving an overall similar lateral shape. EPOS-LHC predicts a lower muon density close to the shower core but higher densities at larger lateral distances. In contrast, EPOS-LHC-R yields enhanced densities near the core, followed by a steep decline beyond approximately $300\,\mathrm{m}$. QGSJet-III shows a qualitatively similar behavior to EPOS-LHC-R, with higher densities near the core and lower densities at larger distances. However, the decrease occurs mainly within about 200\,m from the axis, beyond which the difference stays approximately constant relative to Sibyll~2.3d, e.g.\ about 6\% below it at $E_0 = 10^8$\,GeV. Its predecessor, QGSJet-II-04, is overall more comparable to Sibyll~2.3d, although it predicts a lower muon density at the highest energies.

These differences in shape are relevant for surface arrays, which measure the muon density at a fixed lateral distance rather than the total number of muons. Since EPOS-LHC-R and QGSJet-III concentrate their muons near the shower axis, their density at 800\,m relative to Sibyll~2.3d lies, for $\cos\theta = 0.85$, up to 14 (EPOS-LHC-R) and about 5 (QGSJet-III) percentage points below their difference in the total muon number (Sec.~\ref{sec:Nmu}). The interpretation of the measurement with respect to hadronic models depends on the lateral distance at which the muon number is determined.

\subsection{Slope of the Lateral Distribution}
\label{sec:lat_slope}
To quantify the differences in the lateral density behavior, we fit the lateral distributions using a modified Greisen function~\cite{Greisen:1960wc}:
\begin{equation}
\label{eq:Greisen}
    \rho_\mu = \rho_0 \cdot r^{-\frac{3}{4}} \cdot \left(1+\frac{r}{r_0}\right)^{-\gamma_\mu},
\end{equation}
where $\gamma_\mu$ describes the slope of the lateral distribution and $r_0$ is a scale radius. We fix $r_0$ to Greisen's value of 320\,m, which in his fit to measurements of muons above about 1\,GeV at sea level, with $\gamma_\mu = 2.5$, corresponds to the median radius of the muon distribution~\cite{Greisen:1960wc}. Only $\rho_0$ and $\gamma_\mu$ are fitted, to the logarithm of the density between 35 and 1000\,m from the shower axis, using all radial bins with more than five muons. The slope parameter, $\gamma_\mu$, takes values of about 2.4--3.6 for $\cos\theta = 0.85$ and increases with the primary energy. For $\cos\theta = 0.70$, it is smaller by about 0.5 (about 2.2--3.1), since the muons are produced farther from the ground and therefore spread farther from the axis, while the differences between the models remain similar. As already indicated in Fig.~\ref{fig:ldf}, it depends on the primary mass, with iron showers exhibiting flatter distributions (smaller $\gamma_\mu$) than proton showers.

For the GSF-weighted distributions, the slope is obtained from a fit to the weighted sum of the showers of all primaries, resulting in values between the proton and iron predictions. The uncertainty of the composition has a negligible effect. The slope parameter of EPOS-LHC-R and QGSJet-III deviates most from the other models, e.g.\ by about 5\% between EPOS-LHC-R and Sibyll~2.3d or QGSJet-II-04, and by about 3\% between the two QGSJet models, comparable to the difference in their ratio of low- to high-energy muons (about 4\%). Since the transverse momentum of the parent mesons has nearly the same distribution for all primary particles and interaction models, known as the universality of the muon component~\cite{Cazon:2022msf}, the lateral spread depends mainly on two quantities: the height at which the muons are produced and their energy. Muons produced at larger heights reach the ground farther from the axis, and so do muons of lower energy, which are emitted at larger angles. A softer muon energy spectrum therefore also leads to a flatter distribution. If a model produces its muons higher in the atmosphere but with a harder energy spectrum, the two effects counteract each other. This is the case for Sibyll~2.1 and QGSJet-II-04, which produce their muons earlier (Sec.~\ref{sec:long}) but have a harder spectrum, i.e.\ a lower ratio of low- to high-energy muons (Sec.~\ref{sec:Nmu}), so their slope parameter stays close to that of Sibyll~2.3d, although Sibyll~2.1 produces its muons up to about 60\,g/cm$^2$ higher in the atmosphere. These counteracting effects keep the differences in the slope parameter between the models small. For EPOS-LHC-R and QGSJet-III, in contrast, the deeper muon production dominates and leads to steeper distributions. Overall, however, the model differences amount to only a few percent (about 3\% on average and at most 7\%), so that a precise measurement including detector effects would be required (see Sec.~\ref{sec:further}). In IceTop, such a measurement would not require a separate analysis, since the event-by-event reconstruction of the low-energy muon number also fits a modified Greisen function with a slope parameter to each shower~\cite{IceCube:2023suf,Mark:ICRC2025,Lincoln:ICRC2025}.

\section{Separation of Hadronic Interaction Models}
\label{sec:modelsep}
In this section, we combine the low- and high-energy muon numbers with the apparent maximum muon production depth and quantify how well the hadronic interaction models can be distinguished. Because of its small model differences, the lateral slope parameter is not included. At the end of Sec.~\ref{sec:sep_sys}, we estimate how significantly the post-LHC models would be rejected if a hybrid measurement agrees with Sibyll~2.1, as suggested by the IceTop GeV muon density.

\subsection{Combining Muon Numbers and Production Depth}
\label{sec:combined_i}
\begin{figure*}[tb]
\centering
\includegraphics[width=\textwidth]{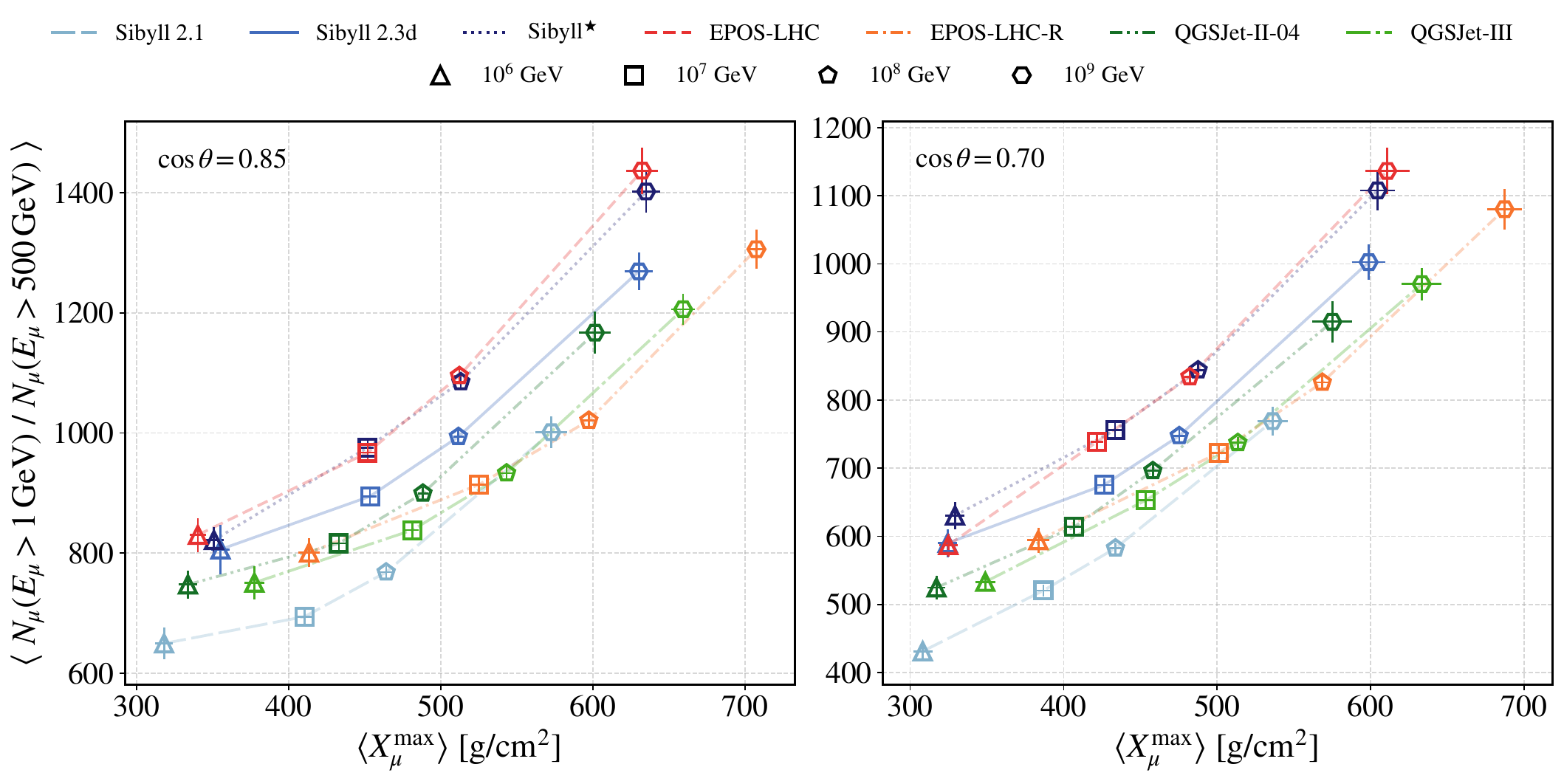}
\caption{Average of the per-shower ratio of low- to high-energy muons computed from all showers, as a function of the average apparent maximum muon production depth, $\langle X_\mu^\mathrm{max}\rangle$, computed from the showers where $X_\mu^\mathrm{max}$ is above ground. The distributions are shown for various hadronic interaction models and primary energies. The uncertainties represent the combined statistical uncertainties and the uncertainties associated with the GSF composition model. Left: $\cos\theta = 0.85$. Right: $\cos\theta = 0.70$.}
\label{fig:mu_prod_depth_GSF_ratio}
\end{figure*}

Figure~\ref{fig:mu_prod_depth_GSF_ratio} shows the average of the per-shower ratio of low- to high-energy muons as a function of the average apparent maximum muon production depth for various hadronic interaction models and primary energies. The $\langle X_\mu^\mathrm{max}\rangle$ axis mainly separates EPOS-LHC-R and QGSJet-III, which produce their muons deepest, from the other models, whereas the ratio axis mainly separates EPOS-LHC and Sibyll$^\bigstar$ from Sibyll~2.1 and the QGSJet models. In this plane, the three Sibyll models as well as the two EPOS models occupy different regions. The largest range along the $\langle X_\mu^{\mathrm{max}}\rangle$ axis can be observed between Sibyll~2.1 and EPOS-LHC-R, which differ by up to about 135\,g/cm$^2$ for $\cos\theta = 0.85$ and 150\,g/cm$^2$ for $\cos\theta = 0.70$, and along the ratio axis between Sibyll~2.1 and EPOS-LHC.

Combining the muon numbers with $X_\mu^\mathrm{max}$ also helps to distinguish differences between the models from a different mass composition. A heavier composition increases the number of muons and shifts $X_\mu^\mathrm{max}$ to smaller atmospheric depths. From proton to iron, the low-energy muon number increases by about 50\%, while $\langle X_\mu^\mathrm{max}\rangle$ decreases by 85--190\,g/cm$^2$ (Sibyll~2.3d, $\cos\theta = 0.85$). This pattern follows from the superposition of nucleon showers and does not rely on the absolute muon numbers predicted by the models. All seven models predict 26--63\% more low-energy muons for iron than for proton showers and a maximum shallower by 40--210\,g/cm$^2$, depending on energy and zenith angle. The differences between several models do not follow this pattern. Sibyll$^\bigstar$ predicts up to 25\% more low-energy muons than Sibyll~2.3d at an almost unchanged $\langle X_\mu^\mathrm{max}\rangle$, whereas a correspondingly heavier composition would decrease it by at least 30\,g/cm$^2$. EPOS-LHC-R predicts more muons and a larger $\langle X_\mu^\mathrm{max}\rangle$, and Sibyll~2.1 fewer muons and a smaller $\langle X_\mu^\mathrm{max}\rangle$, both opposite to the effect of a change in composition.

The pattern also indicates how the models differ. As discussed in Sec.~\ref{sec:long}, the almost unchanged $\langle X_\mu^\mathrm{max}\rangle$ of Sibyll$^\bigstar$ reflects that its modifications change only the type of the produced particles, whereas a shifted $X_\mu^\mathrm{max}$ points to a change at which atmospheric depth the cascade develops, through the cross sections and elasticity of the early interactions, as for EPOS-LHC-R, or through the meson-air interactions at later stages. The other models differ in many aspects at once, so that their pattern cannot be attributed to a single modification. A simultaneous measurement of both observables can therefore identify the differences between Sibyll~2.1, Sibyll$^\bigstar$, and EPOS-LHC-R as model differences, whereas the differences of Sibyll~2.3d, EPOS-LHC, QGSJet-II-04, and QGSJet-III are too small to be distinguished from a moderate change in composition, given the assumed experimental uncertainties (Sec.~\ref{sec:sep_sys}).

Compared with data, the same observables would constrain which kind of modification is compatible with the measurement, e.g.\ an increased muon number at unchanged $X_\mu^\mathrm{max}$, as in Sibyll$^\bigstar$, or a shifted cascade development, as in EPOS-LHC-R, whose deep $X_\mu^\mathrm{max}$ could be tested directly, and whether the deviation is already present at TeV energies. Whether such differences can be resolved depends on the experimental uncertainties, which are discussed in the following.

\subsection{Separation with Experimental Uncertainties}
\label{sec:sep_sys}
To quantify the separation power of a measurement, we compare the GSF-weighted averages $\langle Q\rangle$ of the observables (Sec.~\ref{sec:Nmu}). We compare two models at a time, a model A (row in the figures), which is assumed to describe the data, and a model B (column), which is tested. For the muon observables, the difference is taken relative to model B, $\Delta = \langle Q\rangle_A/\langle Q\rangle_B - 1$, as in the comparison with Sibyll~2.3d in Secs.~\ref{sec:Nmu} and~\ref{sec:long}. For $X_\mu^\mathrm{max}$, we use the absolute difference. The details of the calculation are given in Appendix~\ref{app:calc}.

The predicted difference $\Delta$ has two uncertainties. The first, $\sigma_\mathrm{sim}$, arises from the shower-to-shower fluctuations and the finite number of simulated showers, $N_\mathrm{sim} = 100$ per model, primary, energy, and zenith angle. We estimate it by bootstrap resampling~\cite{Efron:1979bxm}, which also yields the correlations between the observables. The second, $\sigma_\mathrm{GSF}$, arises from the uncertainty of the GSF mass fractions, which we propagate to $\Delta$ with the GSF covariance matrix. Since both models are weighted with the same fractions, most of this uncertainty cancels in $\Delta$, i.e.\ the separation assumes that the composition is known and the same for both models (see Sec.~\ref{sec:combined_i} for the effect of a different composition). To test this assumption, we let the composition of the tested model vary within the GSF uncertainties, independently of the other model, which to first order is equivalent to profiling the composition as a nuisance parameter. The separation at $E_0 = 10^8$\,GeV decreases by less than 1\% with the GSF uncertainty ($\sigma(\langle\ln A\rangle) \approx 0.1$) and by about 2\% on average even with a five times larger uncertainty ($\sigma(\langle\ln A\rangle) \approx 0.5$). At $E_0 = 10^9$\,GeV, where the GSF uncertainty is larger, the separation decreases by up to about 7\%. The separation of EPOS-LHC-R is the most robust, since no change in composition produces more muons together with a deeper maximum.

\begin{figure*}[tb]
\centering
\includegraphics[width=\textwidth]{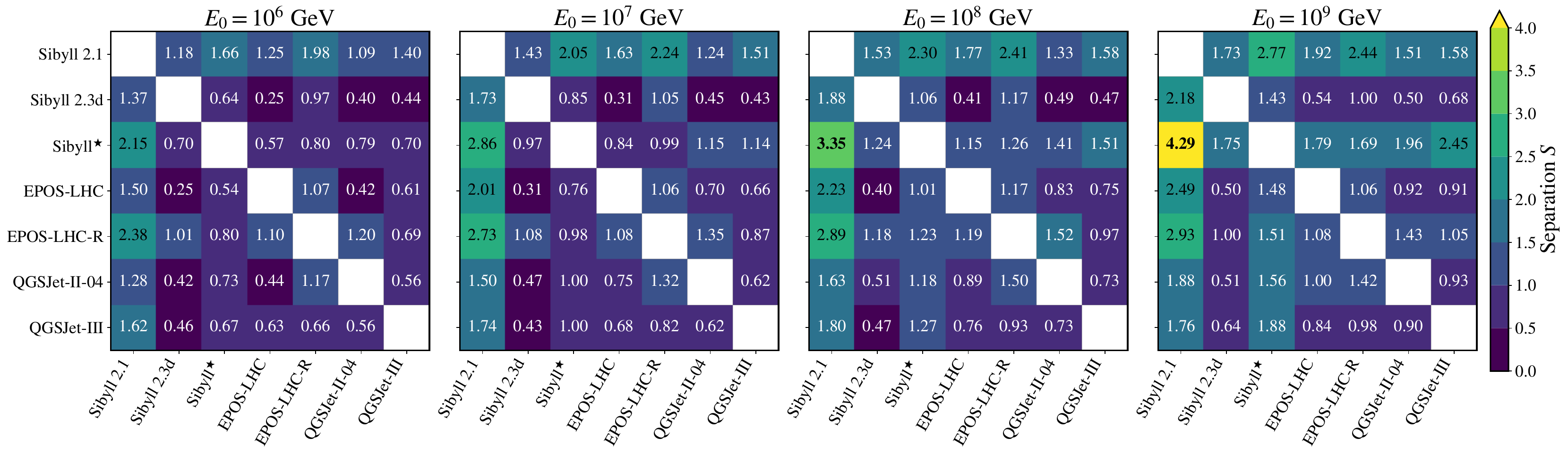}
\caption{Separation $S$ (Eq.~\ref{eq:zsep}) between the hadronic interaction models (row vs.\ column) for the combination of the low- and high-energy muon numbers and $\langle X_\mu^\mathrm{max}\rangle$, with the assumed systematic uncertainties of 15\%, 20\% and 80\,g/cm$^2$, for $\cos\theta = 0.85$ and different primary energies, assuming the GSF composition for both models. The total uncertainty includes the systematic uncertainties, the simulation statistics, and the composition uncertainty. The row model is assumed to describe the data, and $S$ is the median significance with which the column model would be rejected. The separations of the individual observables are shown in Fig.~\ref{fig:syst_sep_full} (Appendix~\ref{app:calc}).}
\label{fig:syst_sep}
\end{figure*}

We assume systematic uncertainties of 15\% on the mean low-energy muon number~\cite{IceCubeCollaboration:2022tla}, 20\% on the mean high-energy muon number~\cite{IceCube:2025baz}, and $80\,\mathrm{g/cm^2}$ on the mean apparent maximum muon production depth. For the ratio of the two muon numbers, the energy-scale uncertainty of 7.5\%~\cite{IceCube:2025baz}, which shifts both muon numbers by about 6.8\% and 6.2\%, largely cancels, leaving $\sqrt{13.4^2 + 19.0^2}\,\% \approx 23\%$. The 80\,g/cm$^2$ for $X_\mu^\mathrm{max}$, for which no IceTop measurement exists yet, are a conservative assumption, almost three times the per-shower resolution without detector effects (Sec.~\ref{sec:long}).

We further assume that enough air showers are measured for the statistical uncertainty of the measured averages to be negligible. For these systematic uncertainties, the separation is then limited mainly by the experimental systematic uncertainty, $\sigma_\mathrm{sys}$, while $\sigma_\mathrm{sim}$ and $\sigma_\mathrm{GSF}$ are small in comparison. They become relevant only when $\sigma_\mathrm{sys}$ is reduced (Sec.~\ref{sec:req_unc}). For a single observable, we define the separation as
\begin{equation}
S = \frac{|\Delta|}{\sqrt{\sigma_\mathrm{sys}^2 + \sigma_{\mathrm{sim}}^2 + \sigma_{\mathrm{GSF}}^2}}\,,
\label{eq:zsep1d}
\end{equation}
i.e.\ the model difference in units of the total uncertainty. For a combination of $n$ observables, the differences form a vector $\vec{\Delta} = (\Delta_1, \ldots, \Delta_n)$, and the separation becomes the Mahalanobis distance~\cite{Mahalanobis:1936}:
\begin{equation}
S = \sqrt{\vec{\Delta}^{\,T}\left(C_\mathrm{sys} + C_\mathrm{sim} + C_\mathrm{GSF}\right)^{-1}\vec{\Delta}}\,,
\label{eq:zsep}
\end{equation}
where $C_\mathrm{sys}$, $C_\mathrm{sim}$, and $C_\mathrm{GSF}$ are the $n\times n$ covariance matrices with the diagonal elements $\sigma_\mathrm{sys}^2$, $\sigma_\mathrm{sim}^2$, and $\sigma_\mathrm{GSF}^2$ of the individual observables. $C_\mathrm{sim}$ and $C_\mathrm{GSF}$ also contain correlations, since all observables are obtained from the same simulated showers and the same composition, while $C_\mathrm{sys}$ is diagonal (see below). $S$ gives the distance between the two predictions in standard deviations along the most sensitive combination of the observables, and corresponds to the median significance with which a test between the two models would reject model B if model A describes the data. We therefore refer to $S = 3$ as a $3\sigma$ separation and say that model B is rejected at $3\sigma$. This holds for the comparison of two given models. A test of a single model against the data without a specified alternative, in which $S^2$ follows a $\chi^2$ distribution with $n$ degrees of freedom, would yield a lower significance for $n > 1$, e.g.\ about $2.2\sigma$ instead of $3\sigma$ for $n = 3$. For a single observable, Eq.~(\ref{eq:zsep}) reduces to Eq.~(\ref{eq:zsep1d}). The relative systematic uncertainties are taken relative to the prediction of the tested model B. If model B were true, a measurement would scatter around its prediction, and the test asks whether the measurement is compatible with this scatter. $S(A,B)$ is therefore not symmetric, $S(A,B)/S(B,A) \approx \langle Q\rangle_A/\langle Q\rangle_B$, which matters only for large model differences.

We treat the systematic uncertainties of the three observables as uncorrelated, since the observables are reconstructed with different methods and, for the high-energy muons, with a different detector. The only common source, the energy scale, shifts the two muon numbers by about 6.8\% and 6.2\% and correlates their systematic uncertainties with a coefficient of about 0.14. Including this correlation changes the combined separation by at most $0.11\sigma$ (median $0.004\sigma$), and no model combination crosses $S = 3$. Even a correlation of 0.5 between the two muon numbers decreases the combined separation by at most 20\%, and increases it for models whose muon numbers shift in opposite directions.

A toy Monte Carlo with pseudo-experiments, in which each experiment draws $N$ showers from the simulations, smears each shower with a per-shower resolution of 15\%, 20\%, and 80\,g/cm$^2$ (for $X_\mu^\mathrm{max}$ conservatively, compared with the resolution of about 30\,g/cm$^2$ in Sec.~\ref{sec:long}), and adds one common systematic shift, reproduces $S$ as the median significance within about $0.1\sigma$. Individual experiments scatter around it by about $\pm1\sigma$, and the result does not change between $N = 100$ and 1000 showers, confirming that the separation is limited by the systematic uncertainties. $S$ is a separation metric under the assumed uncertainties, not an experimental discovery significance, which would require a full maximum likelihood procedure including nuisance parameters.

\begin{table*}[t]
\caption{Separation $S$ (Eq.~\ref{eq:zsep}), i.e.\ the median significance with which three other models would be rejected if the given hadronic interaction model describes the data, using the combination of the low- and high-energy muon numbers and $\langle X_\mu^\mathrm{max}\rangle$ with the assumed systematic uncertainties (15\%, 20\%, 80\,g/cm$^2$): Sibyll~2.3d, the closest model, i.e.\ the model with the smallest $S$, and the most distant model. Each value is given for the primary energy $E_0$ [GeV] and $\cos\theta$ (in brackets) at which the separation is largest. For vertical showers at $E_0 = 10^9$\,GeV, only the two muon numbers are used. The best single observable is given for the comparison with Sibyll~2.3d. It can also be the ratio of the two muon numbers, which is not part of the combination, so that its $S$ can exceed the combined value (EPOS-LHC). The distinctive features refer to the comparison with Sibyll~2.3d (Secs.~\ref{sec:Nmu} and~\ref{sec:long}). Models are ordered by decreasing separation from the closest model. Sibyll~2.3d, the reference, is listed last.}
\label{tab:summary}
\renewcommand{\arraystretch}{1.6}
\begin{ruledtabular}
\begin{tabular}{cccccc}
\rule[-3.2ex]{0pt}{8ex}Model & \parbox[c]{4.0cm}{\centering Most distinctive feature} & \parbox[c]{2.2cm}{\centering Best single observable vs.\ Sibyll~2.3d} & \parbox[c]{2.2cm}{\centering Sibyll~2.3d rejected at} & \parbox[c]{2.6cm}{\centering Closest model rejected at} & \parbox[c]{2.6cm}{\centering Most distant model rejected at} \\
\hline
\rule[-3.2ex]{0pt}{8ex}Sibyll$^\bigstar$ & \parbox[c]{4.0cm}{\centering most low-energy muons at unchanged $X_\mu^\mathrm{max}$} & \parbox[c]{2.2cm}{\centering $N_\mu^\mathrm{GeV}$, $1.7\sigma$\\ ($10^9$, 0.70)} & \parbox[c]{2.2cm}{\centering $1.8\sigma$\\ ($10^9$, 0.70)} & \parbox[c]{2.6cm}{\centering EPOS-LHC-R\\ $1.8\sigma$ ($10^9$, 1.00)} & \parbox[c]{2.6cm}{\centering Sibyll~2.1\\ $4.8\sigma$ ($10^9$, 0.70)} \\
\rule[-3.2ex]{0pt}{8ex}Sibyll~2.1 & \parbox[c]{4.0cm}{\centering fewer low-energy muons, shallowest $X_\mu^\mathrm{max}$} & \parbox[c]{2.2cm}{\centering $N_\mu^\mathrm{GeV}$, $1.8\sigma$\\ ($10^9$, 0.70)} & \parbox[c]{2.2cm}{\centering $1.9\sigma$\\ ($10^9$, 0.70)} & \parbox[c]{2.6cm}{\centering QGSJet-II-04\\ $1.7\sigma$ ($10^9$, 0.70)} & \parbox[c]{2.6cm}{\centering Sibyll$^\bigstar$\\ $3.0\sigma$ ($10^9$, 0.70)} \\
\rule[-3.2ex]{0pt}{8ex}EPOS-LHC-R & \parbox[c]{4.0cm}{\centering deepest $X_\mu^\mathrm{max}$, more low-energy muons} & \parbox[c]{2.2cm}{\centering $\langle X_\mu^\mathrm{max}\rangle$, $1.2\sigma$\\ ($10^8$, 0.70)} & \parbox[c]{2.2cm}{\centering $1.4\sigma$\\ ($10^8$, 0.70)} & \parbox[c]{2.6cm}{\centering EPOS-LHC\\ $1.4\sigma$ ($10^8$, 0.70)} & \parbox[c]{2.6cm}{\centering Sibyll~2.1\\ $3.9\sigma$ ($10^9$, 0.70)} \\
\rule[-3.2ex]{0pt}{8ex}QGSJet-III & \parbox[c]{4.0cm}{\centering deep $X_\mu^\mathrm{max}$} & \parbox[c]{2.2cm}{\centering $N_\mu^\mathrm{GeV}$, $0.6\sigma$\\ ($10^9$, 1.00)} & \parbox[c]{2.2cm}{\centering $0.7\sigma$\\ ($10^9$, 1.00)} & \parbox[c]{2.6cm}{\centering Sibyll~2.3d\\ $0.7\sigma$ ($10^9$, 1.00)} & \parbox[c]{2.6cm}{\centering Sibyll~2.1\\ $2.3\sigma$ ($10^9$, 0.70)} \\
\rule[-3.2ex]{0pt}{8ex}QGSJet-II-04 & \parbox[c]{4.0cm}{\centering more high-energy muons, lower ratio} & \parbox[c]{2.2cm}{\centering $N_\mu^\mathrm{TeV}$, $0.6\sigma$\\ ($10^6$, 1.00)} & \parbox[c]{2.2cm}{\centering $0.7\sigma$\\ ($10^6$, 1.00)} & \parbox[c]{2.6cm}{\centering Sibyll~2.3d\\ $0.7\sigma$ ($10^6$, 1.00)} & \parbox[c]{2.6cm}{\centering Sibyll~2.1\\ $2.2\sigma$ ($10^9$, 0.70)} \\
\rule[-3.2ex]{0pt}{8ex}EPOS-LHC & \parbox[c]{4.0cm}{\centering more low-, fewer high-energy muons, higher ratio} & \parbox[c]{2.2cm}{\centering ratio, $0.6\sigma$\\ ($10^9$, 0.70)} & \parbox[c]{2.2cm}{\centering $0.5\sigma$\\ ($10^9$, 0.70)} & \parbox[c]{2.6cm}{\centering Sibyll~2.3d\\ $0.5\sigma$ ($10^9$, 0.70)} & \parbox[c]{2.6cm}{\centering Sibyll~2.1\\ $2.8\sigma$ ($10^9$, 0.70)} \\
\rule[-3.2ex]{0pt}{8ex}Sibyll~2.3d & \parbox[c]{4.0cm}{\centering reference model} & \parbox[c]{2.2cm}{\centering --} & \parbox[c]{2.2cm}{\centering --} & \parbox[c]{2.6cm}{\centering EPOS-LHC\\ $0.6\sigma$ ($10^9$, 0.70)} & \parbox[c]{2.6cm}{\centering Sibyll~2.1\\ $2.5\sigma$ ($10^9$, 0.70)} \\
\end{tabular}
\end{ruledtabular}
\end{table*}

The resulting separation is shown in Fig.~\ref{fig:syst_sep} for $\cos\theta = 0.85$ (single observables in Fig.~\ref{fig:syst_sep_full}) and summarized for all energies and zenith angles in Table~\ref{tab:summary}. Unless stated otherwise, the values given in this section refer to $\cos\theta = 0.85$. With the assumed experimental uncertainties, the models fall into three groups: Sibyll~2.1 and Sibyll$^\bigstar$, which differ most in their muon content, EPOS-LHC-R, which stands out mainly in $\langle X_\mu^\mathrm{max}\rangle$, and Sibyll~2.3d, EPOS-LHC, QGSJet-II-04, and QGSJet-III, which cannot be distinguished even with all observables combined. In the first group, Sibyll~2.1 and Sibyll$^\bigstar$ differ by up to 60\% in the low-energy muon number (relative to Sibyll~2.1). If Sibyll~2.1 describes the data, Sibyll$^\bigstar$ is rejected at $2.3\sigma$ at $E_0 = 10^8$\,GeV and at up to $3.0\sigma$ for $\cos\theta = 0.70$ at $E_0 = 10^9$\,GeV. EPOS-LHC-R is then rejected at up to $3.0\sigma$ for $\cos\theta = 0.70$, and the other post-LHC models at up to about $2\sigma$. Over all energies and zenith angles (Table~\ref{tab:summary}), if Sibyll~2.1 or Sibyll$^\bigstar$ describes the data, the closest other model is rejected at up to about $1.7\sigma$ and $1.8\sigma$, respectively, and if EPOS-LHC-R describes the data, its closest model at up to about $1.4\sigma$, while for $\cos\theta = 0.85$ EPOS-LHC-R and QGSJet-III differ by at most about $1\sigma$. The models of the third group lie within about $0.7\sigma$ of their closest model. The most sensitive single observable differs between the models: the low-energy muon number for the Sibyll variants, $\langle X_\mu^\mathrm{max}\rangle$ for EPOS-LHC-R, the high-energy muon number for QGSJet-II-04 and their ratio for EPOS-LHC. No single observable is therefore sufficient to test all models.

For most model combinations, using both mean muon numbers yields a separation $S$ about 1.6 times larger than their ratio, since the ratio is insensitive to differences in the overall number of muons, which dominate, e.g., between Sibyll~2.1 and Sibyll$^\bigstar$. The ratio performs slightly better only for a few model combinations whose muon numbers shift in opposite directions, e.g.\ EPOS-LHC and Sibyll~2.3d, which are separated by less than $1\sigma$ in either case. Since the ratio is averaged over the per-shower ratios, it also reflects the shower-by-shower correlation of the two muon numbers. In combination with $\langle X_\mu^\mathrm{max}\rangle$, the ratio yields an about 20\% smaller $S$ than the two muon numbers as well, so we use the two muon numbers in the combination of observables. The ratio nevertheless provides complementary information, since it probes the shape of the muon energy spectrum and can therefore be interpreted even if none of the models describes the measured muon content.

The separation increases with energy mainly through the muon numbers. For $\cos\theta = 0.85$, the median separation of their combination rises from $0.6\sigma$ at $E_0 = 10^6$\,GeV to $1.2\sigma$ at $E_0 = 10^9$\,GeV, whereas that of $\langle X_\mu^\mathrm{max}\rangle$ levels off at about $0.6\sigma$ above $E_0 = 10^8$\,GeV, because an increasing fraction of the maxima lies close to or below the ground. The separation is therefore largest at $E_0 = 10^9$\,GeV and $\cos\theta = 0.70$, where $X_\mu^\mathrm{max}$ still lies above ground. The median separation of the muon numbers alone does not increase with the zenith angle, since the slightly larger differences in the low-energy muon number are small compared with the assumed systematic uncertainties. At $E_0 = 10^9$\,GeV, however, the composition is least certain, and the GSF uncertainty becomes comparable to the statistical uncertainty of the simulations. In addition, at $\cos\theta = 0.85$, the selection of showers with the maximum above ground biases the sample toward heavier primaries (Sec.~\ref{sec:long}). At $E_0 = 10^8$\,GeV, none of these limitations is important, and the median separation of all three observables combined, over all zenith angles, is only marginally lower than at $E_0 = 10^9$\,GeV ($1.2\sigma$ compared with $1.5\sigma$).

Although the steeper lateral distributions of muons predicted by EPOS-LHC-R and QGSJet-III change their differences at 600 or 800\,m (Sec.~\ref{sec:lat}), using the muon number at these distances instead of the total number does not change the conclusions. The separation of QGSJet-III from Sibyll~2.3d, EPOS-LHC, and QGSJet-II-04 increases slightly, that of EPOS-LHC-R from Sibyll~2.1 decreases, and Sibyll~2.3d, EPOS-LHC, QGSJet-II-04, and QGSJet-III still cannot be distinguished at more than about $1\sigma$.

The model differences are also insensitive to the energy thresholds. With a threshold of 700\,GeV instead of 500\,GeV for the high-energy muons at $\cos\theta = 0.70$, which corresponds to the larger slant depth in ice (Sec.~\ref{sec:Nmu}), the model differences change by less than 1 percentage point. With a threshold of 0.5\,GeV instead of 1\,GeV for the low-energy muons, closer to the response of the IceTop tanks, the model spread changes by less than 3 percentage points.

These numbers describe how well the models can be distinguished from each other, which is not the same as how well they can be tested against data. Since none of the current models describes all air-shower measurements consistently~\cite{Albrecht:2021cxw, PierreAuger:2024neu}, a measurement need not lie between the predictions. The GeV muon density measured with IceTop, for instance, is close to the expectations of Sibyll~2.1 for realistic composition models, although Sibyll~2.1 is disfavored by LHC data, and lies below the predictions of EPOS-LHC and QGSJet-II-04, the post-LHC models tested in that analysis, for any of the composition models considered~\cite{IceCubeCollaboration:2022tla}. If a hybrid measurement agrees with the predictions of Sibyll~2.1 also for the high-energy muon number and $X_\mu^\mathrm{max}$, the post-LHC models considered here would deviate from the measurement at $E_0 = 10^8$\,GeV by $1.3\sigma$ (QGSJet-II-04) to $2.4\sigma$ (EPOS-LHC-R) already with the assumed uncertainties (Fig.~\ref{fig:syst_sep}, row Sibyll~2.1). In such a comparison with data, the GSF uncertainty no longer cancels, but at $E_0 = 10^8$\,GeV it amounts to only about 1\% on the absolute muon numbers and changes these values by less than 1\%. The H3a and GST compositions shift the absolute muon numbers at this energy by less than 2\%, which is small compared with the assumed systematic uncertainties. Such a result would not favor Sibyll~2.1, which is disfavored by LHC data, but challenge all current models. The combination of the observables would then indicate whether the deviation arises in the number of muons, in their energy spectrum, or in the depth at which the cascade develops.

\subsection{Required Experimental Uncertainties}
\label{sec:req_unc}

\begin{figure*}[tb]
\centering
\includegraphics[width=\textwidth]{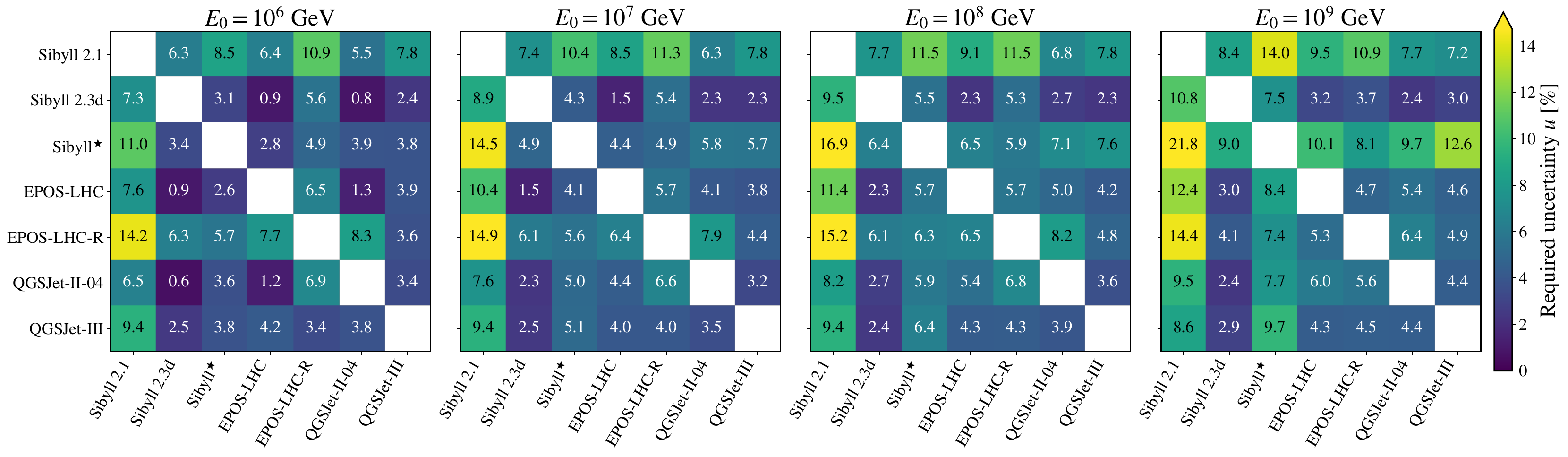}
\caption{Common relative uncertainty $u$ on the GSF-weighted averages of the low- and high-energy muon numbers and $\langle X_\mu^\mathrm{max}\rangle$ (in percent of its value) required to separate two hadronic interaction models (row vs.\ column) at $3\sigma$ (Sec.~\ref{sec:req_unc}), for $\cos\theta = 0.85$ and different primary energies. The row model is assumed to describe the data, and the relative uncertainties refer to the prediction of the tested column model. The statistical uncertainty of the simulations, $\sigma_\mathrm{sim}$, and the uncertainty of the GSF composition, $\sigma_\mathrm{GSF}$, are included. The single observables are shown in Fig.~\ref{fig:required_unc_full} (Appendix~\ref{app:calc}).}
\label{fig:required_unc}
\end{figure*}

The experimental uncertainty required to separate two models at $3\sigma$ depends on which observables are used and which uncertainties are reduced. Values in brackets give the uncertainty required for a $1\sigma$ difference, which would provide a first indication of a model difference, but not a rejection (Figs.~\ref{fig:required_unc_1sigma} and~\ref{fig:required_unc_single_1sigma}, Appendix~\ref{app:calc}). We consider three cases: (i) each observable on its own, (ii) the combination of the three observables with a common relative uncertainty $u$, and (iii) the combination of the three observables with the uncertainty of only one observable reduced, while the other two keep their assumed systematic uncertainties. In case (i), the required uncertainty follows from Eq.~(\ref{eq:zsep1d}) by setting $S = 3$ and replacing $\sigma_\mathrm{sys}$ with the required experimental uncertainty $\sigma_\mathrm{exp}$,
\begin{equation}
\sigma_\mathrm{exp} = \sqrt{\left(|\Delta|/3\right)^2 - \sigma_{\mathrm{sim}}^2 - \sigma_{\mathrm{GSF}}^2}\,.
\label{eq:sigreq}
\end{equation}
A $3\sigma$ separation is therefore possible only if $\sigma_\mathrm{sim}^2 + \sigma_\mathrm{GSF}^2 < (|\Delta|/3)^2$, otherwise not even with a perfect measurement. In case (ii), $u$ is obtained from $\vec{\Delta}^{\,T} (C_\mathrm{sim} + C_\mathrm{GSF} + u^2 I)^{-1}\vec{\Delta} = 9$, where $I$ is the identity matrix and $\langle X_\mu^\mathrm{max}\rangle$ is expressed in percent of its value (the assumed 80\,g/cm$^2$ correspond to about 15\%). In case (iii), the corresponding diagonal element of $C_\mathrm{sys}$ in Eq.~(\ref{eq:zsep}) is reduced until $S = 3$. Figure~\ref{fig:required_unc} shows case (ii), and Fig.~\ref{fig:required_unc_full} also case (i).

At $E_0 = 10^8$\,GeV, for most model combinations, each observable on its own (case i) would have to be measured with an uncertainty of about 3\% (7\%) for the low-energy muon number, or 8\% (25\%) for the combinations involving Sibyll~2.1, less than 3\% (about 6\%) for the high-energy muon number, and about 15\,g/cm$^2$ (45\,g/cm$^2$) for $\langle X_\mu^\mathrm{max}\rangle$. Combining the three observables with a common uncertainty (case ii) relaxes this to about 6\% (19\%), corresponding to about 30\,g/cm$^2$ (100\,g/cm$^2$) on $\langle X_\mu^\mathrm{max}\rangle$, and makes a $3\sigma$ ($1\sigma$) separation possible for all model combinations. The model combinations involving Sibyll~2.1 require about 10\% (28\%), the separation of Sibyll~2.3d from EPOS-LHC and the QGSJet models about 2.5\% (8\%), and the other combinations of these four models about 4\% (13\%). At $1\sigma$, the required common uncertainty therefore exceeds the assumed uncertainties for most model combinations. The results for $\cos\theta = 1.00$ and 0.70 and for the other energies are similar.

In case (iii), in which only one observable is improved while the other two keep their assumed systematic uncertainties (Fig.~\ref{fig:required_unc_single}, Appendix~\ref{app:calc}), already a moderate improvement of the low-energy muon number is effective. The values given in the following refer to $E_0 = 10^8$\,GeV. If Sibyll~2.1 describes the data, an uncertainty of about 6\% instead of 15\% rejects all other models at $3\sigma$, and if one of the other models describes the data, about 8\% rejects Sibyll~2.1. At $1\sigma$, all combinations involving Sibyll~2.1 are already reached with the assumed 15\%. Separating Sibyll$^\bigstar$ and EPOS-LHC-R from each other and EPOS-LHC-R from the QGSJet models requires about 3.5\% (at $1\sigma$, an improvement is only needed for EPOS-LHC-R and QGSJet-III, to about 13\%), and separating Sibyll~2.3d, EPOS-LHC, and QGSJet-II-04 from each other requires 2\% or less. At $1\sigma$, Sibyll~2.3d requires about 3\% to be separated from QGSJet-II-04 and 4\% from EPOS-LHC, and EPOS-LHC and QGSJet-II-04 about 10\%. Improving only the high-energy muon number is considerably less effective. For about half of the model combinations and energies, even a perfect measurement does not reach $3\sigma$, and where it does, the required uncertainty is typically below 5\%, far below the assumed 20\%. At $1\sigma$, about half of the combinations are already reached with the assumed uncertainties, and most of the others require about 7\%. For the combinations involving EPOS-LHC-R and QGSJet-III, $\langle X_\mu^\mathrm{max}\rangle$ is the most efficient observable to improve. EPOS-LHC-R is separated from the other post-LHC models if the uncertainty of $\langle X_\mu^\mathrm{max}\rangle$ is reduced to about 30\,g/cm$^2$, i.e.\ by almost a factor of 3, and from QGSJet-III with about 18\,g/cm$^2$. At $1\sigma$, the assumed 80\,g/cm$^2$ are already sufficient for these combinations, except for QGSJet-III with about 70\,g/cm$^2$. QGSJet-III requires about 10\,g/cm$^2$ (35\,g/cm$^2$) to be separated from Sibyll~2.3d, Sibyll$^\bigstar$, and EPOS-LHC. Sibyll~2.3d and EPOS-LHC, in contrast, cannot be separated even with a perfect measurement of $\langle X_\mu^\mathrm{max}\rangle$, also not at $1\sigma$, and QGSJet-II-04 is separated from these two only with about 7\,g/cm$^2$ (25\,g/cm$^2$ from Sibyll~2.3d and 40\,g/cm$^2$ from EPOS-LHC). The post-LHC models can therefore only be separated if the systematic uncertainties are reduced substantially, for the combinations involving EPOS-LHC-R and QGSJet-III most efficiently in $\langle X_\mu^\mathrm{max}\rangle$ and otherwise in the low-energy muon number. A better measurement of $\langle X_\mu^\mathrm{max}\rangle$ cannot replace an improvement of the low-energy muon number for these models, since the latter remains necessary for separating Sibyll~2.3d from EPOS-LHC and QGSJet-II-04 at $3\sigma$.

For some model combinations, in particular for the high-energy muon number, a $3\sigma$ separation is not possible even with a perfect measurement, because $\sigma_\mathrm{sim}$ and $\sigma_\mathrm{GSF}$ alone exceed $|\Delta|/3$. Here, $\sigma_\mathrm{sim}$ dominates, and $\sigma_\mathrm{GSF}$ is comparable only at $E_0 = 10^9$\,GeV. With four times as many simulated showers, the fraction of model combinations for which a single observable reaches a $3\sigma$ separation with a perfect measurement would increase from 44\% to 71\% for the high-energy muon number and from 86\% to 94\% for the low-energy muon number. Beyond that, the gain is small, since the remaining model combinations differ only marginally. Even then, the required uncertainties of typically below 3\% for the high-energy muon number lie far below the assumed systematic uncertainty of 20\%.


\subsection{Further Observables}
\label{sec:further}
We also investigated further observables that are sensitive to differences between the hadronic interaction models, but are difficult to exploit with the present simulations or the expected experimental precision.

\emph{Full shower distributions.} Instead of only their averages, the full three-dimensional distribution of the two muon numbers and $X_\mu^\mathrm{max}$ can be compared in a likelihood-ratio test. This only affects the statistical uncertainty, which we have assumed to be negligible (Sec.~\ref{sec:sep_sys}), i.e.\ it reduces the number of measured showers needed for a $3\sigma$ separation. Without detector effects, this number decreases by up to a factor of two. If each shower is smeared with the same per-shower resolution as in the toy Monte Carlo (15\%, 20\%, and 80\,g/cm$^2$, Sec.~\ref{sec:sep_sys}), the gain is only about 10\% (at most 25\%). The full distribution does not reduce the limitation by the systematic uncertainties, since a systematic shift moves the whole distribution. Beyond the averages, it adds information through its width and the correlations between the observables, of which the shower-to-shower fluctuations of the low-energy muon number are discussed below.

\emph{Shower-to-shower fluctuations.} For the GSF composition, the shower-to-shower fluctuation of the low-energy muon number is given by the standard deviation $\sigma(N_\mu)$ with $\sigma^2(N_\mu) = \sum_i f_i\,(\sigma_i^2 + \langle N_\mu\rangle_i^2) - \langle N_\mu\rangle^2$, where $\sigma_i$ is the standard deviation for primary $i$, so that it includes the spread between the primaries. The relative fluctuation $\sigma(N_\mu)/\langle N_\mu\rangle$ of the low-energy muon number differs between the models by up to about 50\%, and it is sensitive to differences that are not visible in the averages, e.g.\ between EPOS-LHC and QGSJet-III, or for Sibyll$^\bigstar$, which predicts more muons but smaller fluctuations. With an assumed systematic uncertainty of 15\%, it would add up to about $1\sigma$ to the combined separation of the averages. However, with about 100 simulated showers per primary, the uncertainty of its prediction is up to about 8\% (13\% at $E_0 = 10^9$\,GeV), dominated by the simulation statistics. As a consequence, a $3\sigma$ separation is reachable for at most about one third of the model combinations even with a perfect measurement, compared to 74--100\% if only the composition uncertainty is taken into account. With an order of magnitude more simulated showers, this uncertainty would decrease to about 3\% (6\% at $E_0 = 10^9$\,GeV, where the composition uncertainty contributes substantially), making the fluctuations a useful complementary observable.

\emph{Slope of the lateral distribution.} For the slope parameter $\gamma_\mu$ (Sec.~\ref{sec:lat_slope}),  obtained at ground level without detector effects, the differences between the models are about 3\% on average and at most 7\%. For the model combinations that cannot be separated with the averages, they are at most 3\%. A separation would thus require a precision of about 1\% on $\gamma_\mu$, including detector effects, which are not considered here.

\emph{Primary-energy scaling of the muon number.} The slope $\beta = \mathrm{d}\ln\langle N_\mu\rangle/\mathrm{d}\ln E_0$ differs between the models by at most 0.05, and by about 0.01 for most model combinations. Measuring such differences would require an energy-dependent systematic uncertainty of about 1--2\% over several decades in energy and a well-known evolution of the composition with energy.

\section{Conclusions}
We have studied the muon component of simulated extensive air showers under IceCube conditions for seven hadronic interaction models, assuming the mixed cosmic-ray composition of the GSF 2026 model. The models differ most in the number of low-energy muons, by up to about 50\%, compared with about 22\% in the number of high-energy muons and about 150\,g/cm$^2$ in the apparent maximum muon production depth. The ratio of low- to high-energy muons differs by up to about 49\%, between Sibyll~2.1 and EPOS-LHC. If H3a or GST is used instead of GSF, these differences change by at most about 2 percentage points in the muon numbers and 5\,g/cm$^2$ in $\langle X_\mu^\mathrm{max}\rangle$ up to $E_0 = 10^8$\,GeV, and by up to 6 percentage points and 14\,g/cm$^2$ at $E_0 = 10^9$\,GeV. The model differences are therefore robust against the assumed composition.

The three observables are complementary. The muon numbers mainly reflect the fraction of energy that remains in the hadronic cascade in each interaction, and $X_\mu^\mathrm{max}$ mainly where the cascade develops, through the cross sections and elasticity of the first interactions and the meson-air interactions at later stages. Since the most sensitive observable differs between the models, no single observable is sufficient to test all of them. Their combination also distinguishes model differences from a change in composition. A heavier composition increases the muon numbers and shifts $X_\mu^\mathrm{max}$ to smaller depths, a pattern that follows from the superposition of nucleon showers and is predicted by all models (Sec.~\ref{sec:combined_i}). The differences of Sibyll~2.1, Sibyll$^\bigstar$, and EPOS-LHC-R do not follow this pattern and therefore cannot be mimicked by a different composition.

With the systematic uncertainties of current IceCube measurements, 15\% and 20\% on the low- and high-energy muon numbers, and a conservative 80\,g/cm$^2$ on $\langle X_\mu^\mathrm{max}\rangle$, only the models that differ most can be distinguished. Sibyll~2.1 is separated from Sibyll$^\bigstar$ and from EPOS-LHC-R by $3.0\sigma$ at $E_0 = 10^9$\,GeV and $\theta \approx 46^\circ$ if Sibyll~2.1 describes the data, and by $4.8\sigma$ and $3.9\sigma$, respectively, if Sibyll$^\bigstar$ or EPOS-LHC-R describes the data. If EPOS-LHC-R describes the data, all other models deviate from it by at least about $1.4\sigma$ at $\theta \approx 46^\circ$. Sibyll~2.3d, EPOS-LHC, QGSJet-II-04, and QGSJet-III, in contrast, cannot be distinguished at more than about $1\sigma$, and their differences are too small to be distinguished from a moderate change in composition. The separation is largest at the highest energies and the largest zenith angles, where, however, the mass composition is least certain.

Separating the post-LHC models requires substantially smaller uncertainties (values in brackets for a $1\sigma$ difference). At $E_0 = 10^8$\,GeV, improving only $\langle X_\mu^\mathrm{max}\rangle$ to about 30\,g/cm$^2$ separates EPOS-LHC-R from the other post-LHC models (at $1\sigma$ already with the assumed 80\,g/cm$^2$), and to about 18\,g/cm$^2$ (70\,g/cm$^2$) also from QGSJet-III. The four most similar models require a common uncertainty of about 2.5\% (8\%) on all three observables or, if only one observable is improved while the other two keep their assumed uncertainties, about 2\% (3\%) on the low-energy muon number or, for QGSJet-III, about 10\,g/cm$^2$ (35\,g/cm$^2$) on $\langle X_\mu^\mathrm{max}\rangle$. Improving only the high-energy muon number is much less effective.

A comparison with data can be more conclusive than the comparison between the models, since none of the current models describes all air-shower measurements consistently and a measurement may lie outside the range of the predictions. For realistic composition models, the GeV muon density measured with IceTop is close to the expectations of the pre-LHC model Sibyll~2.1 and below those of the post-LHC models EPOS-LHC and QGSJet-II-04. If a hybrid measurement agrees with Sibyll~2.1 also for the high-energy muon number and $X_\mu^\mathrm{max}$, all post-LHC models considered here would deviate from it at $E_0 = 10^8$\,GeV by $1.3\sigma$ (QGSJet-II-04) to $2.4\sigma$ (EPOS-LHC-R) already with the assumed uncertainties. Since Sibyll~2.1 is disfavored by LHC data, such a result would challenge all current models, and the combination of the observables would indicate where in the cascade the deviation arises.

Among the further observables, the shower-to-shower fluctuations of the low-energy muon number are sensitive to model differences that are not visible in the averages and could become a useful complementary observable with larger simulation sets. The slope of the lateral distribution and the primary-energy scaling of the muon number differ between the models by only a few percent. The steeper lateral distributions of EPOS-LHC-R and QGSJet-III, however, change their differences in the muon density at 600 or 800\,m by up to about 14 percentage points compared with the total muon number, so that the interpretation of a density measurement at a fixed distance depends on the model.

Methods to reconstruct both muon numbers in individual showers have been presented in Refs.~\cite{IceCube:2023suf,Mark:ICRC2025,Lincoln:ICRC2025,LillyICRC25,Draper_2026}. Coincident measurements of IceTop and the in-ice detector, and in the future of IceCube-Gen2~\cite{IceCube-Gen2:2020qha}, could thus show at which stage of the cascade the muon deficit in the simulations arises, and whether it reflects the number of muons produced or the depth at which the cascade develops. In addition, radio antennas at the surface can measure the depth of the shower maximum in the same showers. Such antennas are installed at IceTop together with scintillation detectors~\cite{Haungs:2019ylq, IceCube:2023zne} and are planned for the surface array of IceCube-Gen2. This would constrain the composition largely independently of the muon observables and further reduce the degeneracy between a change in composition and a model difference.

\begin{acknowledgments}
We thank Tanguy Pierog, Lincoln Draper, and Ralph Engel for helpful discussions. The authors acknowledge the support and resources from the Center for High Performance Computing at the University of Utah. F.\,R. acknowledges funding from the German Research Foundation (DFG), via the Collaborative Research Center SFB1491 ``Cosmic Interacting Matters - From Source to Signal''.
\end{acknowledgments}


\appendix
\section{Simulation Settings}
\label{app:sim}
The air showers are simulated with CORSIKA~7.7550 for Sibyll~2.1, Sibyll~2.3d, Sibyll$^\bigstar$, EPOS-LHC, and QGSJet-II-04, and with CORSIKA~7.8010 for EPOS-LHC-R and QGSJet-III. Hadronic interactions below a laboratory energy of 80\,GeV are simulated with FLUKA~2024.1~\cite{Ferrari:2005zk, Ballarini:2024fluka}, for EPOS-LHC-R below 30\,GeV, the default of CORSIKA~7.8010 for this model. The energy cuts are 50\,MeV for hadrons and muons, 10\,MeV for electrons, and 2\,MeV for photons. No thinning is applied, so that every particle above these cuts is followed individually, and the per-shower muon numbers and their fluctuations are not affected by thinning weights. The electromagnetic component is simulated with EGS4. Charm production is enabled in the Sibyll models (option SIBCHM), and EPOS and QGSJet are used with their default settings. For Sibyll$^\bigstar$, we use the mixed variant of Ref.~\cite{Riehn:2024prp} with enhanced $\rho^0$ and baryon-antibaryon production (``RHO0 \& BARYON ENHANCEMENT 2'' in Sibyll~2.3d-$\star$). The muon production depth is taken from the additional muon information (option MUADDI), and the atmosphere is the South Pole atmosphere for April (ATMOD~33)~\cite{DeRidder:2019ofg}, with the observation level at 2840\,m and the geomagnetic field of the South Pole.

\section{Calculation of the Model Separation}
\label{app:calc}
\begin{figure*}[p]
\centering
\includegraphics[width=\textwidth,height=0.85\textheight,keepaspectratio]{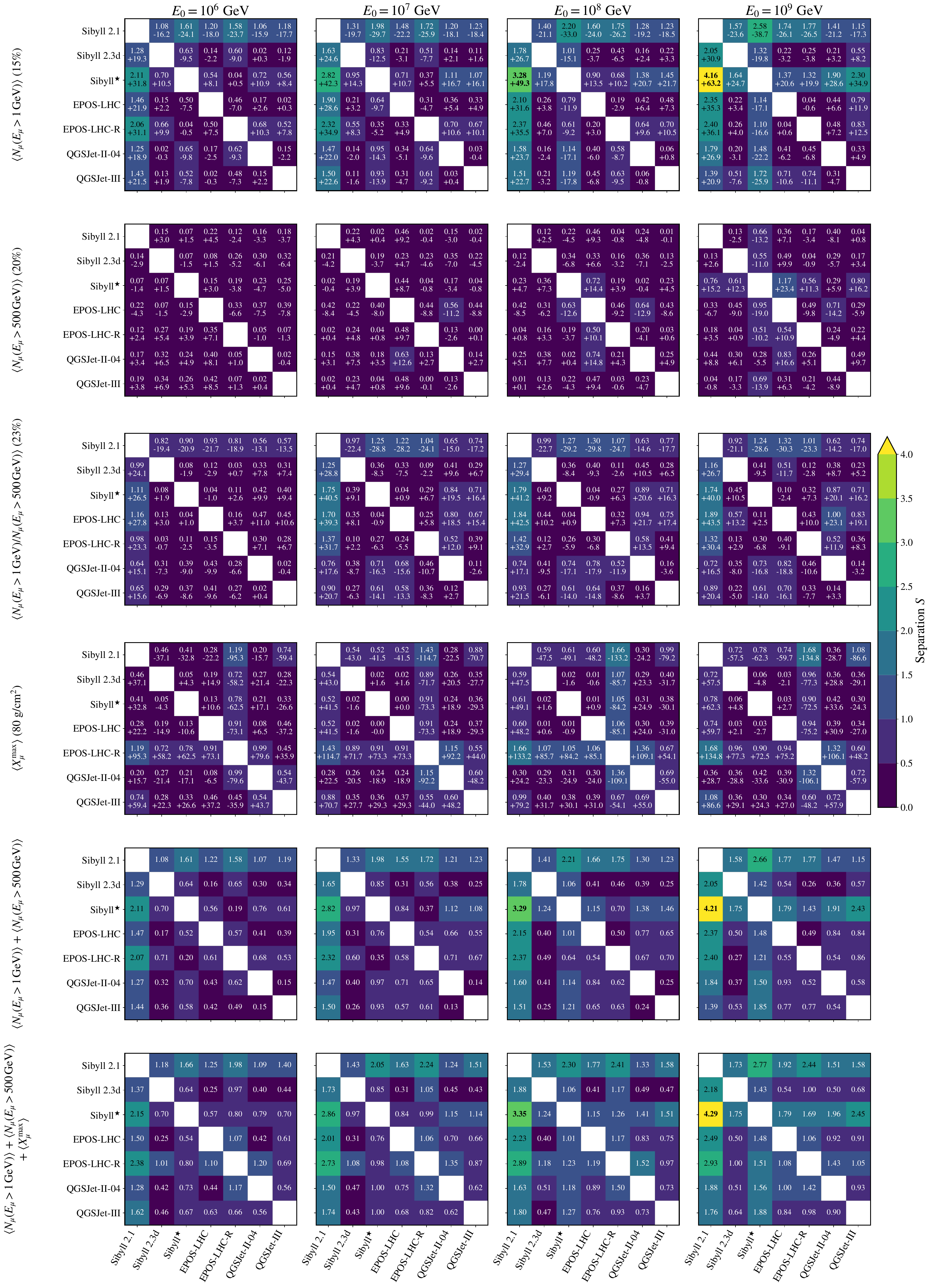}
\caption{Full version of Fig.~\ref{fig:syst_sep}, including the single observables: separation $S$ (Eq.~\ref{eq:zsep}), i.e.\ the model difference in units of its total uncertainty (systematic, simulation statistics and composition), between the hadronic interaction models (row vs.\ column) using the GSF-weighted averages, for $\cos\theta = 0.85$ and different primary energies (columns). Rows: low-energy muon number, high-energy muon number, their ratio, $\langle X_\mu^\mathrm{max}\rangle$, and the combinations of the two muon numbers without and with $\langle X_\mu^\mathrm{max}\rangle$. The assumed systematic uncertainties are given in the row labels. Second number in each cell: model difference $\Delta = 100\,(\langle Q\rangle_\mathrm{row}/\langle Q\rangle_\mathrm{column} - 1)$ in percent for the muon observables and $\langle X_\mu^\mathrm{max}\rangle_\mathrm{row} - \langle X_\mu^\mathrm{max}\rangle_\mathrm{column}$ in g/cm$^2$. The row model is assumed to describe the data, and the relative systematic uncertainties refer to the prediction of the tested column model.}
\label{fig:syst_sep_full}
\end{figure*}

\begin{figure*}[p]
\centering
\includegraphics[width=\textwidth,height=0.85\textheight,keepaspectratio]{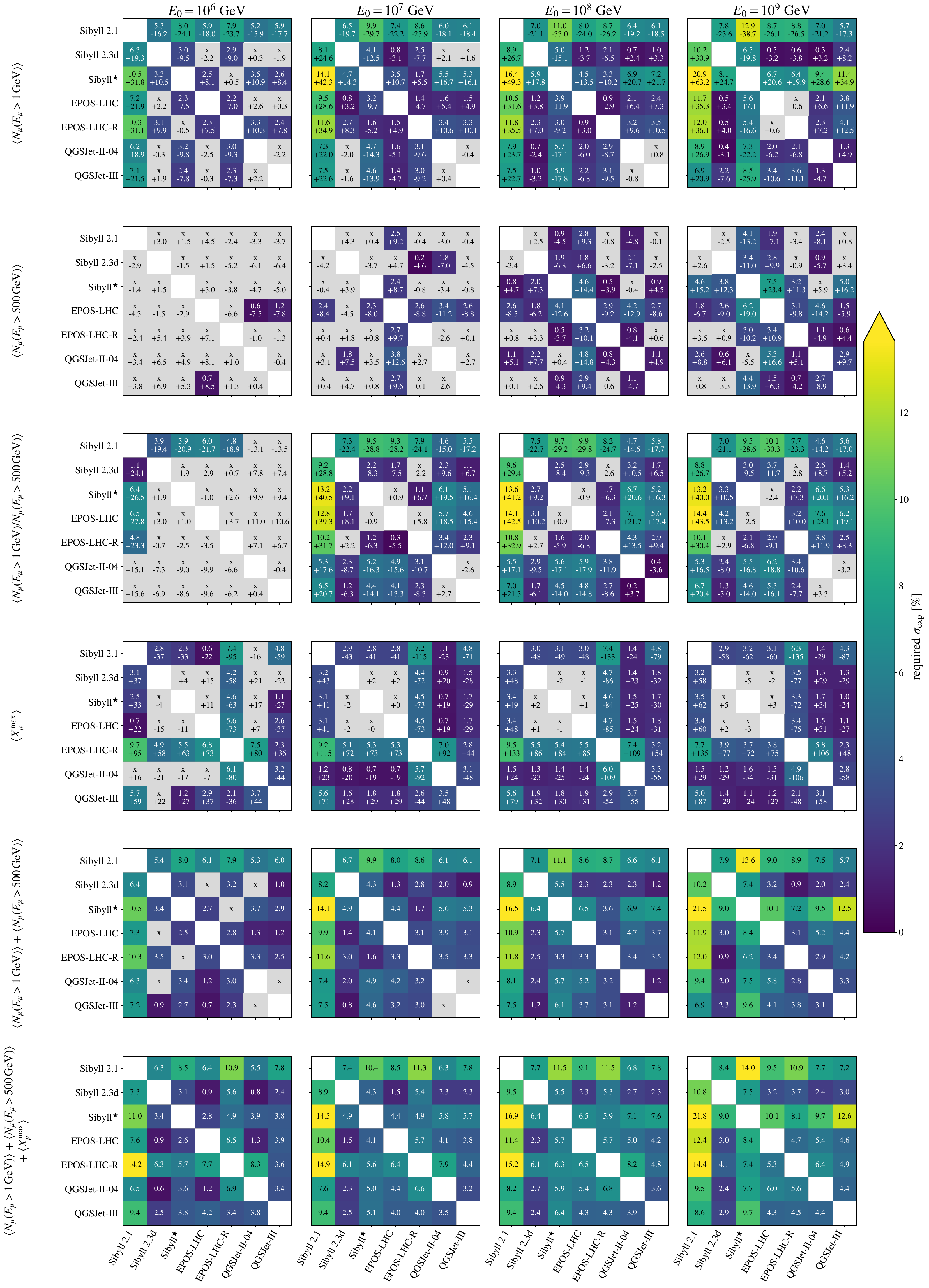}
\caption{Full version of Fig.~\ref{fig:required_unc}, including the single observables: experimental uncertainty on the GSF-weighted averages required to separate two hadronic interaction models (row vs.\ column) at $3\sigma$ (Eq.~\ref{eq:sigreq}), for $\cos\theta = 0.85$ and different primary energies (columns). Rows: low-energy muon number, high-energy muon number, their ratio, $\langle X_\mu^\mathrm{max}\rangle$, and the combinations of the two muon numbers without and with $\langle X_\mu^\mathrm{max}\rangle$ (common uncertainty $u$). $X_\mu^\mathrm{max}$ is given in percent of $\langle X_\mu^\mathrm{max}\rangle$ of the column model. The row model is assumed to describe the data, and the relative uncertainties refer to the prediction of the tested column model.
 The statistical uncertainty of the simulations, $\sigma_\mathrm{sim}$, and the uncertainty of the GSF composition, $\sigma_\mathrm{GSF}$, are included. Grey cells (x): not reachable, since $\sqrt{\sigma_\mathrm{sim}^2 + \sigma_\mathrm{GSF}^2}$ alone exceeds $|\Delta|/3$. Second number in each cell: model difference $\Delta = 100\,(\langle Q\rangle_\mathrm{row}/\langle Q\rangle_\mathrm{column} - 1)$ in percent (in g/cm$^2$ for $X_\mu^\mathrm{max}$).}
\label{fig:required_unc_full}
\end{figure*}

\begin{figure*}[p]
\centering
\includegraphics[width=\textwidth,height=0.85\textheight,keepaspectratio]{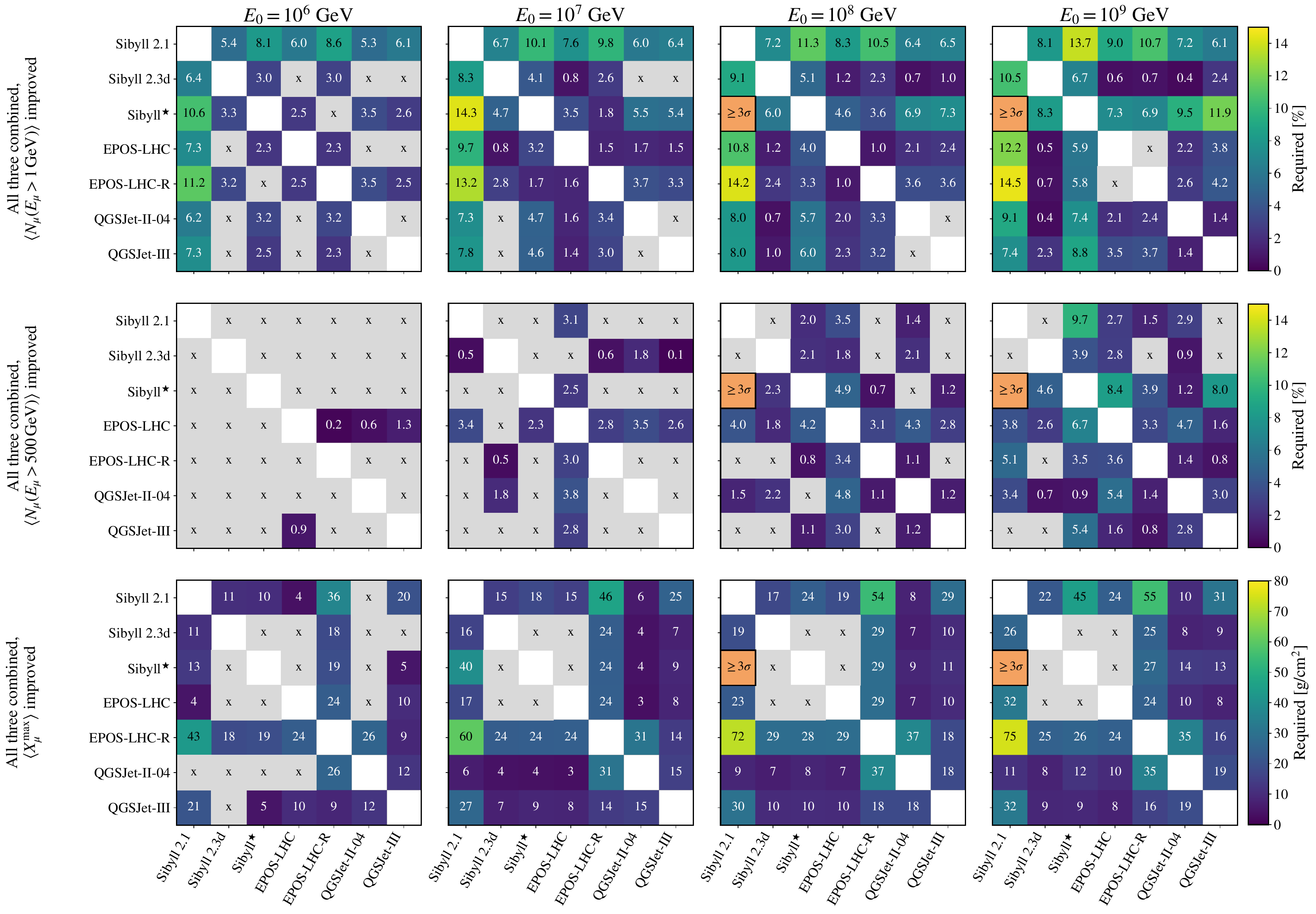}
\caption{Required experimental uncertainty for a $3\sigma$ separation of two hadronic interaction models (row vs.\ column) with the combination of the low- and high-energy muon numbers and $\langle X_\mu^\mathrm{max}\rangle$, if only one observable is improved (rows) while the other two keep their assumed systematic uncertainties of 15\%, 20\%, and 80\,g/cm$^2$ (case iii, Sec.~\ref{sec:req_unc}), for $\cos\theta = 0.85$ and different primary energies (columns). The row model is assumed to describe the data, and the relative uncertainties refer to the prediction of the tested column model. The statistical uncertainty of the simulations and the uncertainty of the GSF composition are included. Grey cells (x): not reachable by improving this observable alone. Orange cells ($\geq 3\sigma$): already separated at $3\sigma$ with the assumed uncertainties.}
\label{fig:required_unc_single}
\end{figure*}

\begin{figure*}[p]
\centering
\includegraphics[width=\textwidth]{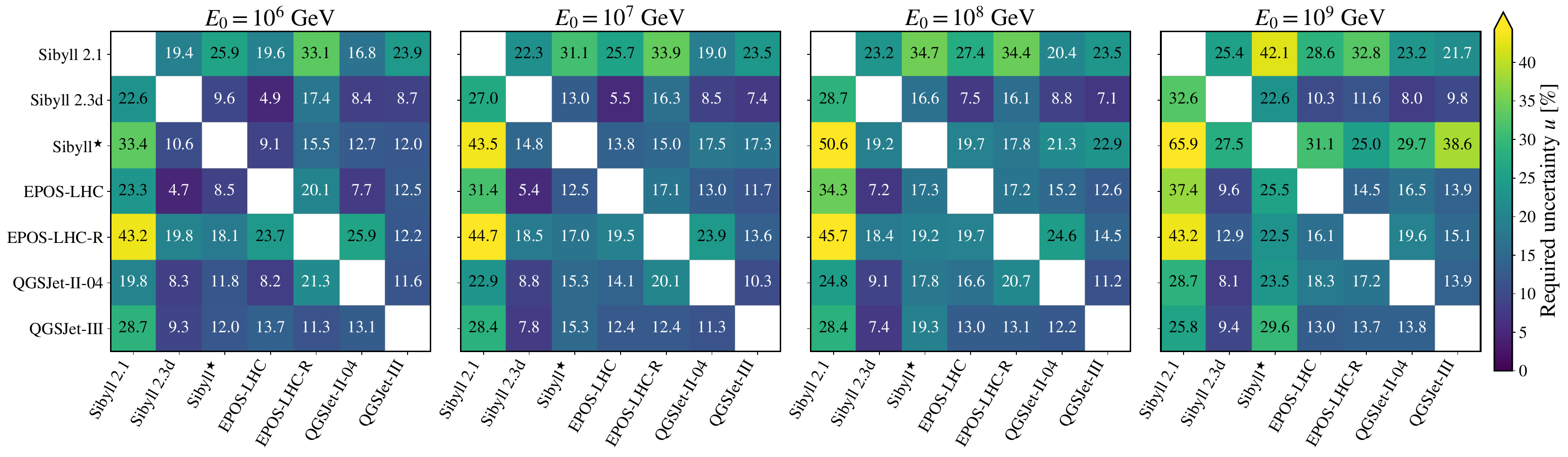}
\caption{Same as Fig.~\ref{fig:required_unc}, but for a $1\sigma$ difference between the models: common relative uncertainty $u$ on the low- and high-energy muon numbers and $\langle X_\mu^\mathrm{max}\rangle$ (in percent of its value) required for $S = 1$, for $\cos\theta = 0.85$ and different primary energies.}
\label{fig:required_unc_1sigma}
\end{figure*}

\begin{figure*}[p]
\centering
\includegraphics[width=\textwidth,height=0.85\textheight,keepaspectratio]{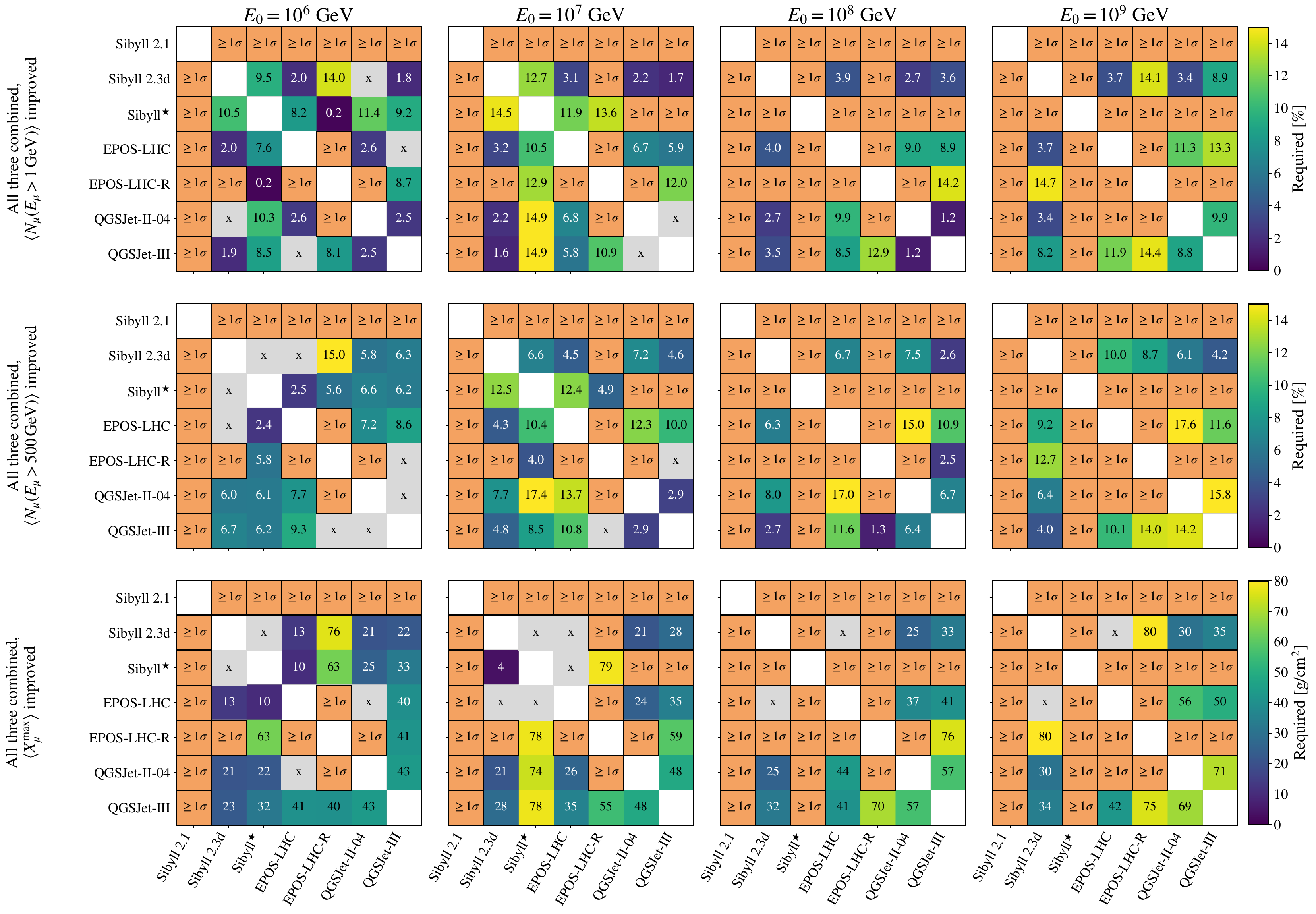}
\caption{Same as Fig.~\ref{fig:required_unc_single}, but for a $1\sigma$ difference between the models. Orange cells ($\geq 1\sigma$): the models already differ by at least $1\sigma$ with the assumed uncertainties of 15\%, 20\%, and 80\,g/cm$^2$, which is the case for about two thirds of the model combinations. Grey cells (x): not reachable by improving this observable alone.}
\label{fig:required_unc_single_1sigma}
\end{figure*}

Figures~\ref{fig:syst_sep}--\ref{fig:required_unc_single_1sigma} and the numbers given in Sec.~\ref{sec:modelsep} are obtained as follows, separately for each primary energy and zenith angle:
\begin{enumerate}
\item For each hadronic interaction model and primary (proton, helium, oxygen, iron), we use the simulated showers (100 per energy, zenith angle, and model) and determine for every shower $N_\mu(E_\mu>1\,\mathrm{GeV})$, $N_\mu(E_\mu>500\,\mathrm{GeV})$, and $X_\mu^\mathrm{max}$. $X_\mu^\mathrm{max}$ is only used for showers in which the maximum lies above ground. If fewer than 20 such showers are available for any primary, $X_\mu^\mathrm{max}$ is not used for this model and energy, while the muon numbers are always computed from all showers.
\item From these showers, we compute the per-primary averages $\langle N_\mu^\mathrm{GeV}\rangle_i$, $\langle N_\mu^\mathrm{TeV}\rangle_i$, $\langle X_\mu^\mathrm{max}\rangle_i$, the average of the per-shower ratio $\langle N_\mu^\mathrm{GeV}/N_\mu^\mathrm{TeV}\rangle_i$, and the second moment $\langle (N_\mu^\mathrm{GeV})^2\rangle_i$.
\item These are combined with the GSF fractions $f_i$ of the four mass groups at the given primary energy into the predictions of the model: $\langle N_\mu^\mathrm{GeV}\rangle$, $\langle N_\mu^\mathrm{TeV}\rangle$, the per-shower ratio $\langle N_\mu^\mathrm{GeV}/N_\mu^\mathrm{TeV}\rangle$, $\sigma(N_\mu^\mathrm{GeV})$, $\sigma(N_\mu^\mathrm{GeV})/\langle N_\mu^\mathrm{GeV}\rangle$, and $\langle X_\mu^\mathrm{max}\rangle$.
\item For each combination of models A (row) and B (column), the differences $\Delta = \langle Q\rangle_A/\langle Q\rangle_B - 1$ of the muon observables are computed relative to the column model, as in Figs.~\ref{fig:diff_ratio_percent} and~\ref{fig:mu_prod_depth_GSF} with Sibyll~2.3d as reference, while $X_\mu^\mathrm{max}$ is compared as an absolute difference. For a combination of observables, the differences form the vector $\vec{\Delta}$. The relative systematic uncertainties refer to the column model, which is tested, so that $S$ is the median significance with which the column model is rejected if the row model describes the data, and it is not symmetric (Sec.~\ref{sec:sep_sys}).
\item The covariance matrix $C_\mathrm{sim}$ of the differences describes the scatter expected for an independent set of simulated showers. We obtain it by resampling (bootstrap) the showers of each primary 400 times, applying the selection of showers with $X_\mu^\mathrm{max}$ above ground in each resample. This yields the covariance matrix of the per-primary averages of all observables, including their correlations, which is propagated to $\vec{\Delta}$ for both models in linear approximation (numerical derivatives). As a cross-check, we recompute the differences directly for 2000 independently resampled sets of showers and GSF mass fractions. The uncertainties obtained in this way agree with the linear approximation within about 5\% on average and 11\% at most, also for the largest model differences.
\item The covariance matrix $C_\mathrm{GSF}$ is obtained in the same way by propagating the covariance matrix of the GSF mass fractions to $\vec{\Delta}$. Since the same fractions enter both models, only the part that changes the difference between the models remains.
\item The separation $S$ (Eq.~\ref{eq:zsep}) is computed with a diagonal $C_\mathrm{sys}$ containing the assumed systematic uncertainties. The required uncertainty follows from Eq.~(\ref{eq:sigreq}) for single observables (case i). For the combination with a common uncertainty (case ii), $u$ is obtained by solving $\vec{\Delta}^{\,T}(C_\mathrm{sim} + C_\mathrm{GSF} + u^2 I)^{-1}\vec{\Delta} = 9$ numerically, with the $X_\mu^\mathrm{max}$ difference expressed in percent of $\langle X_\mu^\mathrm{max}\rangle$ of the column model, so that all observables are in the same units. If only one observable is improved (case iii), $C_\mathrm{sys}$ contains the assumed systematic uncertainties, and the diagonal element of this observable is reduced numerically until $S = 3$. If $S < 3$ even when this element is set to zero, the separation cannot be reached by improving this observable alone. For a $1\sigma$ difference (Figs.~\ref{fig:required_unc_1sigma} and~\ref{fig:required_unc_single_1sigma}), $S = 1$ is used instead of $S = 3$.
\end{enumerate}

\clearpage
\bibliography{apssamp}

\end{document}